\pdfoutput=1
\documentclass[aps,prl,twocolumn,10pt,superscriptaddress,longbibliography,floatfix]{revtex4-2}
\usepackage{iftex}
\ifPDFTeX
  \usepackage[T1]{fontenc}
  \usepackage{lmodern}
\fi
\usepackage{amsmath,amssymb,bm}
\usepackage{graphicx}
\usepackage{booktabs}
\usepackage{xcolor}
\usepackage[colorlinks=true,linkcolor=blue!65!black,citecolor=blue!65!black,urlcolor=blue!65!black]{hyperref}

\newcommand{\ket}[1]{|#1\rangle}
\newcommand{\bra}[1]{\langle #1|}

\newcommand{\Tr}{\operatorname{Tr}}

\begin{document}

\title{Polaritonic Many-Body Scars in an Interacting Fermion Lattice}

\author{Zexian Guo}
\affiliation{School of Physics, Zhejiang University, Hangzhou 310027, China}
\author{Yizhe Zhao}
\affiliation{School of Physics, Zhejiang University, Hangzhou 310027, China}
\author{Kai Chang}
\affiliation{School of Physics, Zhejiang University, Hangzhou 310027, China}
\author{Lei Ying}
\email{leiying@zju.edu.cn}
\affiliation{School of Physics, Zhejiang University, Hangzhou 310027, China}

%\date{\today}

\begin{abstract}
Can collective light--matter excitations remain coherent at finite excitation density in a thermalizing fermion lattice? We identify exact polaritonic many-body scars in an interacting two-dimensional fermion lattice coupled to a single cavity mode. When a shift by the cavity momentum aligns the band dispersions, destructive interference cancels doublon--holon creation on every bond, embedding an exact Tavis--Cummings sector in a chaotic spectrum even without global pseudospin conservation. Photon injection into the filled valence band selectively excites this sector and induces coherent revivals. This subspace stays closed under coherent driving and cavity loss at exact matching, with strong on-site repulsion limiting leakage under band-mass mismatch. Resonant pumping then selects nonthermal dark and bright steady states with suppressed charge-current fluctuations, while turning off the drive distinguishes them by releasing stored dark-state excitations as a delayed flash.
\end{abstract}

\maketitle

Quantum many-body scars provide a prominent paradigm of weak ergodicity breaking in isolated interacting systems~\cite{Bernien2017,Turner2018,Turner2018PRB,Ho2019PRL,Lin2019PRL,Choi2019PRL,Michailidis2020PRX,Surace2020PRX,Serbyn2021,Moudgalya2022,Chandran2023,Kerschbaumer2025PRL,Ren2025PRXQ}. Embedded within an otherwise thermal spectrum, these atypical eigenstates violate the eigenstate thermalization hypothesis~\cite{Deutsch1991,Srednicki1994,Rigol2008,DAlessio2016}, often exhibit anomalously low spatial entanglement, and can form algebraic towers or dynamically decoupled subspaces~\cite{Shiraishi2017,Moudgalya2018Exact,Moudgalya2018,Bull2019PRL,Schecter2019PRL,Pakrouski2020,ORea2020,Ren2021PRL,Guo2023PRB,Moudgalya2024PRX,Desaules2021PRL,Yang1989PRL,Mark2020,Moudgalya2020,Dong2023SciAdv}. While programmable Rydberg, cold-atom, and superconducting simulators have observed scarred revivals through site-resolved preparation and readout~\cite{Bernien2017,Bluvstein2021Science,Jepsen2022NatPhys,Su2023PRR,Zhang2023NatPhys,Dong2023SciAdv,AustinHarris2025PRL}, extending nonthermal many-body dynamics to strongly correlated solids remains a challenge.

Cavity light offers a natural way to excite and probe collective electronic motion without addressing individual lattice sites~\cite{Mazza2019PRL,GarciaVidal2021Science,Bloch2022Nature,Schlawin2022}. At strong coupling, photons hybridize with matter excitations to form polaritons~\cite{Deng2010RMP,Carusotto2013RMP}. In strongly correlated systems, however, such hybridization can open new relaxation channels while also promoting collective coherence. Recent studies of many-body scarring in cavity-quantum electrodynamics with atoms~\cite{Hosseinabadi2026PRXQ,HeSong2026,han2026matter} raise a fundamental question for correlated solids. Does coupling to light destroy existing nonthermal states, or can it create new hybrid states in which light and matter jointly evade thermalization?

\begin{figure}[!t]
    \centering
    \includegraphics[width=0.95\columnwidth]{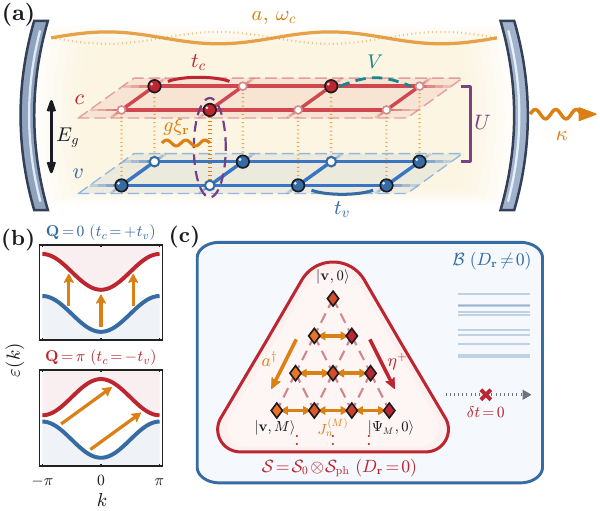}
    \caption{Model and scar mechanism. (a) 2D correlated two-band fermions ($c,v$; hoppings $t_c,t_v$; gap $E_g$; interactions $U,V$) coupled at strength $g\xi_{\mathbf{r}}$ to a cavity mode ($a,\omega_c$, loss $\kappa$). A representative on-site exciton is enclosed by the dashed oval. (b) Band-matching condition $\varepsilon_v(\mathbf{k})=\varepsilon_c(\mathbf{k}+\mathbf{Q})$ for uniform ($\mathbf{Q}=0, t_c=+t_v$) and staggered ($\mathbf{Q}=\boldsymbol{\pi}, t_c=-t_v$) branches. (c) Zero-doublon scar triangle $\mathcal{S}=\mathcal{S}_0\otimes\mathcal{S}_{\mathrm{ph}}$ ($D_{\mathbf{r}}=0$) with Tavis--Cummings couplings $J_n^{(M)}$, decoupled from the chaotic bulk $\mathcal{B}$ ($D_{\mathbf{r}}\neq 0$) at zero band-mass mismatch ($\delta t=0$).}
    \label{fig:schematic}
\end{figure}

In this paper, we show that cavity light can selectively excite and control \emph{polaritonic many-body scars} in an interacting two-band fermionic system on a two-dimensional square lattice [Fig.~\ref{fig:schematic}]. When the two kinetic dispersions coincide after a shift by the cavity momentum, destructive interference cancels the hopping processes that would create empty and doubly occupied sites. The resulting collective exciton subspace couples to cavity photons to form an exact Tavis--Cummings sector embedded in a chaotic many-body spectrum. Optical excitation from the filled valence band produces coherent revivals and, at saturation, a macroscopic photon burst. Coherent pumping and cavity loss preserve the scar sector, allowing the drive to select dark or bright steady states. Strong Hubbard repulsion sustains this optical control under imperfect band matching.

\textit{Model and spectral properties.---}Consider spinless two-band (or two-layer) fermions $\alpha\in\{c,v\}$ at half-filling ($N_f=\sum_{\mathbf{r}}n_{\mathbf{r}}=N$, with $n_{\mathbf{r}}=n_{\mathbf{r},c}+n_{\mathbf{r},v}$) on an $N$-site 2D square lattice coupled linearly to a single bosonic cavity mode $a$ with frequency $\omega_c$ and unimodular spatial profile $\xi_{\mathbf{r}}=e^{i\mathbf{Q}\cdot\mathbf{r}}$ [Fig.~\ref{fig:schematic}(a)]:
\begin{equation}
    H = T \!+\! E_g\eta^z \!+\! H_{\mathrm{C}} \!+\! H_{\mathrm{DH}} \!+\! \omega_c a^\dagger a \!+\! \frac{g}{\sqrt{N}}(a\eta^+\!+\!a^\dagger\eta^-),
    \label{eq:H_total}
\end{equation}
where $E_g$ is the band gap, $g$ is the collective coupling, and $\eta^+=\sum_{\mathbf{r}}\xi_{\mathbf{r}}c_{\mathbf{r}}^\dagger v_{\mathbf{r}}$, $\eta^-=(\eta^+)^\dagger$, $\eta^z=\frac{1}{2}\sum_{\mathbf{r}}q_{\mathbf{r}}$ obey $[\eta^+,\eta^-]=2\eta^z$~\cite{Dicke1954PR,Tavis1968PR} with local polarization $q_{\mathbf{r}}=n_{\mathbf{r},c}-n_{\mathbf{r},v}$. Writing $D_{\mathbf{r}}=n_{\mathbf{r},c}n_{\mathbf{r},v}$ for the on-site doublon operator, the kinetic and Coulomb Hamiltonians read
\begin{equation}
\begin{aligned}
    T &= -\sum_{\langle\mathbf{r},\mathbf{r}'\rangle,\alpha}\big(t_{\alpha} \alpha_{\mathbf{r}}^\dagger \alpha_{\mathbf{r}'}  + \mathrm{H.c.}\big), \\
    H_{\mathrm{C}} &= U\sum_{\mathbf{r}} D_{\mathbf{r}} + V\sum_{\langle\mathbf{r},\mathbf{r}'\rangle}(n_{\mathbf{r}}-1)(n_{\mathbf{r}'}-1),
\end{aligned}
\label{eq:H_kin_C}
\end{equation}
with on-site repulsion $U$, nearest-neighbor interaction $V$, and uniform hopping energy scale $t_0\equiv(|t_c|+|t_v|)/2$. We further include generic doublon-dependent density shifts and Hirsch-type correlated hopping $H_{\mathrm{DH}}=\sum_{\langle\mathbf{r},\mathbf{r}'\rangle}\big[W_1 D_{\mathbf{r}}q_{\mathbf{r}'}+W_1' D_{\mathbf{r}'}q_{\mathbf{r}}+(W_c c_{\mathbf{r}}^\dagger c_{\mathbf{r}'}n_{\mathbf{r},v}n_{\mathbf{r}',v}+W_v v_{\mathbf{r}}^\dagger v_{\mathbf{r}'}n_{\mathbf{r},c}n_{\mathbf{r}',c}+\mathrm{H.c.})\big]$ to lift residual bulk symmetries without artificial multi-site projectors~\cite{Shiraishi2017} [see Supplemental Material (SM)~\cite{SM}].

Exact decoupling arises from two microscopic mechanisms. First, creating an exciton with $\eta^+$ across any bond $\delta\mathbf{r}=\mathbf{r}'-\mathbf{r}$ opens two hopping paths ($c$ vs.\ $v$) that interfere destructively ($[T,\eta^+]=0$) whenever 
\begin{equation}
    t_v = e^{i\mathbf{Q}\cdot\delta\mathbf{r}}\,t_c
    \;\Longleftrightarrow\;
    \varepsilon_v(\mathbf{k}) = \varepsilon_c(\mathbf{k}+\mathbf{Q}),
    \label{eq:matching}
\end{equation}
bringing the single-particle band dispersions $\varepsilon_{c,v}(\mathbf{k})$ into coincidence after a momentum shift $\mathbf{Q}$ [Fig.~\ref{fig:schematic}(b)]. For real hoppings, Eq.~\eqref{eq:matching} selects a uniform branch ($\mathbf{Q}=0, t_c=+t_v=t_0$) valid on arbitrary lattices and a staggered branch ($\mathbf{Q}=\boldsymbol{\pi}, t_c=-t_v=t_0$) gauge-equivalent on bipartite lattices~\cite{SM}. Second, acting repeatedly with $\eta^+$ on the filled valence insulator $\ket{\mathbf{v}}=\prod_{\mathbf{r}}v_{\mathbf{r}}^\dagger\ket{0}$ generates the $(N+1)$-dimensional zero-doublon ladder $\mathcal{S}_0=\mathrm{span}\{\ket{\Psi_n}\}_{n=0}^N$, with $\ket{\Psi_n}=\sqrt{(N-n)!/(N!\,n!)}(\eta^+)^n\ket{\mathbf{v}}$. Every state in $\mathcal{S}_0$ satisfies $n_{\mathbf{r}}=1$ and $D_{\mathbf{r}}=0$, so that $H_{\mathrm{C}}$ and $H_{\mathrm{DH}}$ vanish identically on $\mathcal{S}_0$ while the bulk $\mathcal{B}$ ($D_{\mathbf{r}}\neq 0$) thermalizes chaotically [Fig.~\ref{fig:schematic}(c)]. Thus the factorized subspace $\mathcal{S}=\mathcal{S}_0\otimes\mathcal{S}_{\mathrm{ph}}$ (with photonic Fock space $\mathcal{S}_{\mathrm{ph}}$ and projector $P_{\mathcal{S}}=P_{\mathcal{S}_0}\otimes\mathbb{I}_{\mathrm{ph}}$) decouples exactly for arbitrary $U,V,g$, all couplings in $H_{\mathrm{DH}}$, common-mode disorder $\sum_{\mathbf{r}}\mu_{\mathbf{r}}n_{\mathbf{r}}$, and cavity detuning $\Delta_{\mathrm{c}}\equiv E_g-\omega_c$.

\begin{figure}[tbp]
    \centering
    \includegraphics[width=\linewidth]{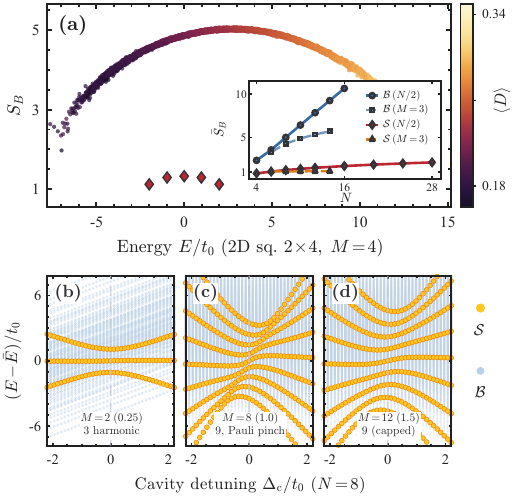}
    \caption{Exact spectral properties at $U=1.4\,t_0$. (a) 2D ($2\times 4, M=4$) spatial entanglement entropy $S_B$ vs.\ $E/t_0$ colored by doublon fraction $\langle D\rangle$, with bipartition $((A\cup \mathrm{ph})\mid B)$; inset contrasts volume-law bulk $\mathcal{B}$ ($M=N/2$) against logarithmic scars $\mathcal{S}$ ($\frac{1}{2}\ln N$) and fixed-$M=3$ area-law plateaus. (b)--(d) Full-Hilbert zero-momentum ($K=0$, $N=8$) eigenenergy scatter plots vs.\ cavity detuning $\Delta_{\mathrm{c}}/t_0$, distinguishing exact polaritonic scar branches $\mathcal{S}$ (gold, $\langle P_{\mathcal{S}}\rangle=1$) embedded inside the chaotic thermal bulk $\mathcal{B}$ (pale blue, $\langle P_{\mathcal{S}}\rangle=0$) for $M=2$ (dilute), $M=8$ (saturated, Pauli pinching), and $M=12$ (photon-excess, capped at $N+1=9$).}
    \label{fig:eth_spectrum}
\end{figure}

In conserved total-excitation sectors $\Lambda=(\eta^z+N/2)+a^\dagger a = M$, the orthonormal states $\ket{\Phi_n^{(M)}}=\ket{\Psi_n}\otimes\ket{M-n}_{\mathrm{ph}}$ ($n=0,\dots,d_M-1$, $d_M=\min(M,N)+1$) form horizontal rows of the scar triangle [Fig.~\ref{fig:schematic}(c)], governed by a tridiagonal Tavis--Cummings structure with diagonal entries $n\Delta_{\mathrm{c}}$ (up to a sector constant) and couplings
\begin{equation}
    J_n^{(M)} = \frac{g}{\sqrt{N}}\sqrt{(n+1)(M-n)(N-n)}.
    \label{eq:Jn_TC}
\end{equation}
Diagonalizing each row yields exact scar eigenstates (written for $M\le N$; for $M>N$, an overall $(a^\dagger)^{M-N}$ factors out):
\begin{equation}
    \ket{\mathcal{S}_\alpha^{(M)}} = \sum_{n=0}^{M} c_{\alpha,n}\ket{\Phi_n^{(M)}} \propto \prod_{k=1}^{M}(a^\dagger\!+\!\lambda_{\alpha,k}\eta^+)\ket{\mathbf{v},0}.
    \label{eq:scar_product}
\end{equation}
For any $M,N\ge 2$, fermionic Pauli blocking $(1-n/N)$ in Eq.~\eqref{eq:Jn_TC} splits the roots $\{\lambda_{\alpha,k}\}$ apart and forbids collapsing Eq.~\eqref{eq:scar_product} into any single-generator power $(\mu a^\dagger+\lambda\eta^+)^M\ket{\mathbf{v},0}$~\cite{SM}, distinguishing these correlated scars from single-operator towers like Yang's $\eta$-pairing states~\cite{Yang1989PRL,Mark2020,Moudgalya2020}. We note that the same scar manifold also translates to an extended Hubbard model with $\eta$-pairing states coupled to a global pair-converting bosonic mode via the Shiba duality~\cite{SM}. Additionally, beyond the rotating-wave approximation, counter-rotating and dipole self-energy terms remain strictly closed within $\mathcal{S}$ at exact band matching, preserving exact scar decoupling while breaking $M$ conservation into intra-scar Dicke dynamics at ultrastrong coupling $g/\omega_c\gtrsim 0.1$~\cite{SM}.

\begin{figure*}[tbp]
    \centering
    \includegraphics[width=0.85\linewidth]{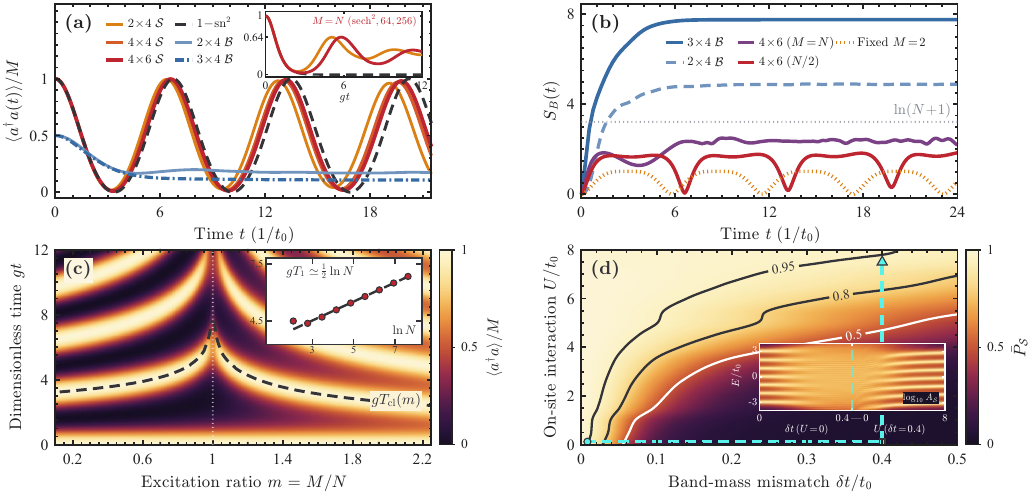}
    \caption{Nonlinear dynamics and Mott prethermalization. (a) Off-saturation ($M=N/2$) 2D revivals $\langle a^\dagger a(t)\rangle/M$ ($2\times 4$--$4\times 6$) converging to $1-\mathrm{sn}^2(gt\mid 1/2)$ vs.\ damped bulk controls $\mathcal{B}$; inset: $M=N$ photon bursts ($N=64, 256$) breaking $\mathrm{sech}^2(gt)$. (b) Spatial entropy $S_B(t)$ contrasting thermal saturation ($\mathcal{B}$) against bounded $4\times 6$ scar oscillations ($<\ln(N+1)$) and fixed-$M=2$ oscillations. (c) Dynamical phase map of $\langle a^\dagger a(t)\rangle/M$ in $(m, gt)$ at $N=256$ with $gT_{\mathrm{cl}}(m)$ (dashed); inset: $gT_1\simeq\frac{1}{2}\ln N$ at $m=1$. (d) Time-averaged scar survival $\bar{P}_{\mathcal{S}}(\delta t/t_0, U/t_0)$ on a 2D $3\times 4$ lattice ($N=12, M=6$); inset: scar-projected spectral density $\log_{10}A_{\mathcal{S}}$ swept along the light-blue parameter trajectory ($\delta t/t_0:0\to 0.4$ at $U=0$, then $U/t_0:0\to 8$ at $\delta t=0.4\,t_0$).}
    \label{fig:nonlinear_dynamics}
\end{figure*}

Below, we simulate the full interacting Hilbert space whenever the bulk $\mathcal{B}$ participates and reduce $H$ to Eq.~\eqref{eq:Jn_TC} for strictly inside-scar diagnostics under Eq.~\eqref{eq:matching}. Figure~\ref{fig:eth_spectrum} presents exact spectral properties below the Mott gap ($U=1.4\,t_0$; default parameters in SM~\cite{SM}). Partitioning the lattice into equal spatial halves $A$ and $B$, we compute the entanglement entropy $S_B = -\Tr(\rho_B\ln\rho_B)$ with $\rho_B = \Tr_{A\cup\mathrm{ph}}\ket{\psi}\bra{\psi}$. Exact diagonalization on a 2D $2\times 4$ lattice at $M=4$ [Fig.~\ref{fig:eth_spectrum}(a)] cleanly isolates five zero-doublon scars ($\langle D\rangle=0$, where $D=\frac{1}{N}\sum_{\mathbf{r}}D_{\mathbf{r}}$) far below the thermal entanglement band inside a Wigner--Dyson chaotic bulk~\cite{SM}. Across system sizes [Fig.~\ref{fig:eth_spectrum}(a), inset], fixed excitation ratio $m\equiv M/N=1/2$ separates linear volume-law bulk entropy ($S_B\propto N$) from logarithmic scars ($S_B\sim\frac{1}{2}\ln N$), whereas fixed $M=3$ yields an area-law plateau~\cite{SM}. Sweeping the cavity detuning $\Delta_{\mathrm{c}}$ preserves exact scarring identically, as shown directly in the full-Hilbert zero-momentum ($K=0$) eigenenergy scatter plots at $N=8$ shifted by the scar-band center $\bar{E}$ [Figs.~\ref{fig:eth_spectrum}(b)--(d)]: discrete polaritonic scar branches $\mathcal{S}$ ($\langle P_{\mathcal{S}}\rangle=1$, gold) pass through the dense chaotic continuum $\mathcal{B}$ ($\langle P_{\mathcal{S}}\rangle=0$, pale blue) without hybridization. Increasing $M$ traverses three distinct spectral regimes---a dilute harmonic regime ($M=2, m=0.25$), a saturated regime ($M=8, m=1$) showing level compression near $\Delta_{\mathrm{c}}=0$ due to Pauli blocking, and a photon-excess regime ($M=12, m=1.5$) truncated at $N+1=9$ branches with widened splitting ($\propto\sqrt{m}$) and restored harmonicity. Complementary light--matter entanglement and closed-system Heisenberg metrology inside $\mathcal{S}$~\cite{Hauke2016NatPhys,Desaules2022PRB} are detailed in SM~\cite{SM}.

\textit{Dynamical features.---}Injecting $M$ photons into the valence insulator prepares $\ket{\mathbf{v}}\otimes\ket{M}_{\mathrm{ph}}\in\mathcal{S}$ with unit overlap, launching coherent photon--exciton revivals [Fig.~\ref{fig:nonlinear_dynamics}(a)]. Full-Hamiltonian 2D tensor-network simulations up to $4\times 6$ ($N=24$)~\cite{Haegeman2016,Yang2020,Fishman2022,SM} confirm exact zero-doublon confinement and clean convergence to periodic Jacobi elliptic revivals at $M=N/2$, contrasting with rapid thermal damping of bulk controls $\mathcal{B}$. Correspondingly, $S_B(t)$ [Fig.~\ref{fig:nonlinear_dynamics}(b)] separates extensive thermal growth from bounded logarithmic oscillations strictly below $\ln(N+1)$ (even at $M=N$) and area-law oscillations at fixed $M=2$. Across $m=M/N$ [Fig.~\ref{fig:nonlinear_dynamics}(c)], periodic revivals appear on both sides of a narrow critical region at saturation ($m=1$). Away from $m=1$, chiral symmetry cancels leading dispersion and delays wavepacket collapse linearly in $N$, $t_{\mathrm{col}}\propto (1-m)^2 N/g$; right at $m=1$, the classical orbit slows down along the unstable separatrix $\mathrm{sech}^2(gt)$ until finite-$N$ fluctuations trigger a macroscopic photon burst [Fig.~\ref{fig:nonlinear_dynamics}(a), inset]. The classical revival period $T_{\mathrm{cl}}(m)$ and critical burst dwell time $T_1(N)$ obey [inset of Fig.~\ref{fig:nonlinear_dynamics}(c)] $T_{\mathrm{cl}}(m) = 2\mathcal{K}(m)/g$ for $m<1$ and $2\mathcal{K}(m^{-1})/(g\sqrt{m})$ for $m>1$, where $\mathcal{K}$ is the complete elliptic integral of the first kind. The first revival time for $m=1$ is $T_1   \simeq (1/2g)\ln N$~\cite{SM}.

Breaking band matching Eq.~\eqref{eq:matching} via a band-mass mismatch ($\delta t\equiv t_c-t_v$ for $\mathbf{Q}=0$, or $t_c+t_v$ for $\mathbf{Q}=\boldsymbol{\pi}$) introduces a perturbation $V_{\mathrm{pert}}\propto\delta t$ that couples $\mathcal{S}_0$ only to single-doublon states ($P_{\mathcal{S}_0}V_{\mathrm{pert}}P_{\mathcal{S}_0}=0$). Tracking the scar survival $\langle P_{\mathcal{S}}\rangle(t)=\Tr[P_{\mathcal{S}}\rho(t)]$ and its time average $\bar{P}_{\mathcal{S}}$ on a 2D $3\times 4$ lattice ($N=12, M=6$) reveals a crossover across the single-doublon threshold $U_c$ [Fig.~\ref{fig:nonlinear_dynamics}(d); see SM~\cite{SM} for finite-size scaling of $U_c$]. For weak repulsion ($U\lesssim U_c$), coupling to the single-doublon continuum causes rapid Fermi's Golden Rule decay ($\tau_{\mathcal{S}}\propto(\delta t)^{-2}$). Once $U>U_c$, the Mott gap suppresses doublon creation and opens a broad \emph{Mott-gapped prethermal regime} where the scar lifetime $\tau_{\mathcal{S}}$ grows exponentially with $U/t_0$~\cite{Strohmaier2010PRL,Sensarma2010PRB,Abanin2017CMP,Mori2018JPB,Lin2020PRR}. Sweeping the parameters along the light-blue trajectory in Fig.~\ref{fig:nonlinear_dynamics}(d) illustrates this melting and recovery directly in the scar-projected spectral density $A_{\mathcal{S}}(E)=\Tr[P_{\mathcal{S}}\delta(E-H)]$ (inset): raising $\delta t/t_0$ from $0$ to $0.4$ at $U=0$ broadens the discrete polariton peaks into a continuum, while increasing $U/t_0$ from $0$ to $8$ restores well-resolved peaks. Parameter-free Fermi's Golden Rule matching across $\delta t$, second-order Schrieffer--Wolff analysis across $U_c$, and finite-size benchmarks on 1D and 2D lattices (including next-nearest-neighbor hoppings) are detailed in SM~\cite{SM}.

\begin{figure}[tbp]
    \centering
    \includegraphics[width=0.85\linewidth]{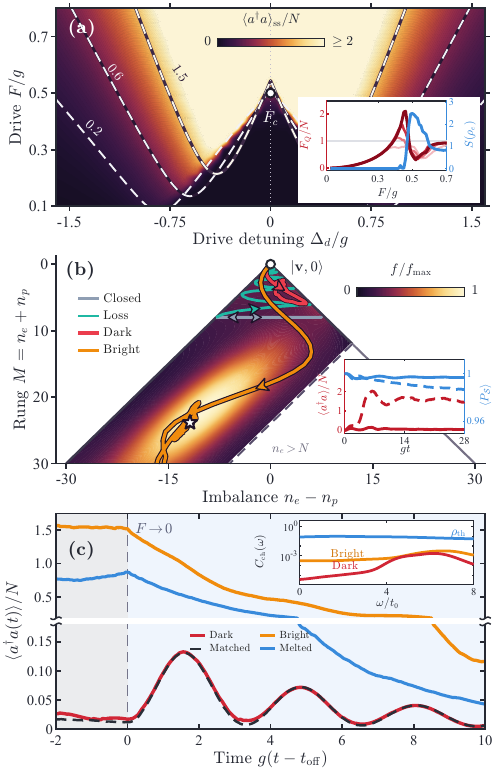}
    \caption{Driven-dissipative control and verification at $\kappa=0.35g$. (a) Steady-state emission $\langle a^\dagger a\rangle_{\mathrm{ss}}/N$ in $(\Delta_d/g, F/g)$ ($N=12$) with semiclassical contours (dashed); inset ($\Delta_d=0$): reduced electronic QFI $F_Q[\rho_e,\eta^z]/N$ ($N=8,16,32,64$, red, left axis) and entropy $S(\rho_e)$ ($N=64$, blue, right axis). (b) Scar-triangle trajectories (2D $3\times 4$, $N=12$, $\delta t=0.12\,t_0, U=6\,t_0$) in rung $M=n_e+n_p$ vs.\ $n_e-n_p$ over the bright Fock distribution $f/f_{\max}$ (star) for undriven lossless (Closed, $M=8$), pure cavity loss (Loss, $F=0$), sub-threshold (Dark, $F=0.36g$), and above-threshold (Bright, $F=0.54g$) regimes; inset: $\langle a^\dagger a(t)\rangle/N$ (red, left axis) and $\langle P_{\mathcal{S}}\rangle(t)$ (blue, right axis) for Dark (solid) and Bright (dashed). (c) Pump-off dynamics (2D $3\times 4$, $N=12$, $F\to 0$ at $t_{\mathrm{off}}$) for Dark ($U=6\,t_0, \delta t=0.12\,t_0$), exact-matching dark scar (Matched, $\delta t=0$), Bright ($0.54g$), and full-Hilbert melted bulk (Melted, $U=2\,t_0, F=0.36g, \delta t=0.12\,t_0$): Dark emits a superradiant flash matching Matched, whereas Bright and Melted decay monotonically. Note the change in vertical scale across the break at $0.18$. Inset: charge current-current spectral function $C_{\mathrm{ch}}(\omega)$ at $U=6\,t_0$ vs.\ energy-matched thermal bulk $\rho_{\mathrm{th}}$.}
    \label{fig:open_system}
\end{figure}

\textit{Driven-dissipative control.---}Consider an open cavity with photon loss rate $\kappa$ and coherent drive $H_d = F\sqrt{N}(a+a^\dagger)$ of normalized amplitude $F$ and frequency $\omega_d$. In the rotating frame generated by $\Lambda$ at resonance $\omega_c=E_g$, the drive detuning is $\Delta_d=\omega_c-\omega_d$. Because $a$ and $a^\dagger$ act purely on $\mathcal{S}_{\mathrm{ph}}$ and commute with $P_{\mathcal{S}_0}$, the Lindblad master equation $\dot{\rho}=\mathcal{L}\rho$ and scar superoperator projector $\mathcal{P}_{\mathcal{S}}(\cdot) = P_{\mathcal{S}}(\cdot)P_{\mathcal{S}}$ obey exact Liouvillian invariance at $\delta t=0$:
\begin{align}
    \mathcal{L}\rho &= -i\big[H - \omega_d\Lambda + H_d,\rho\big] + \kappa\mathcal{D}[a]\rho, \nonumber \\
    \mathcal{D}[a]\rho &= a\rho a^\dagger - \frac{1}{2}\{a^\dagger a,\rho\},\quad 
    (1-\mathcal{P}_{\mathcal{S}})\mathcal{L}\mathcal{P}_{\mathcal{S}} = 0.  \label{eq:lindblad} 
\end{align}
Unlike passive decoherence-free subspaces~\cite{Buca2019NatComm,Wang2024PRL}, noisy scars with Liouvillian spectral transitions~\cite{Ma2025PRL}, or lossy collective-spin cavities~\cite{Mondal2026}, Eq.~\eqref{eq:lindblad} permits continuous optical pumping to steer the state across the entire 2D scar triangle without leaking into $\mathcal{B}$. Below we adopt a realistic strong-coupling loss $\kappa=0.35g$~\cite{SM}.

Figure~\ref{fig:open_system}(a) maps the steady-state emission $\langle a^\dagger a\rangle_{\mathrm{ss}}/N$ (in $\rho_{\mathrm{ss}}$ solving $\mathcal{L}\rho_{\mathrm{ss}}=0$) across $(\Delta_d/g, F/g)$ at $N=12$, bounded by detuned polariton branches and semiclassical contours~\cite{SM}. On resonance ($\Delta_d=0$), destructive interference between the pump and collective exciton radiation drives a cooperative dissipative transition at $F_c = g/2$~\cite{Carmichael1980JPB,Iemini2018PRL,Ferioli2023NatPhys}: in the thermodynamic limit, $\langle a^\dagger a\rangle_{\mathrm{ss}}/N$ vanishes throughout the \emph{dark-scar regime} ($F<F_c$) and grows as $4(F^2-F_c^2)/\kappa^2$ in the macroscopic \emph{bright phase} ($F>F_c$). Diagnosing the reduced electronic steady state $\rho_e=\Tr_{\mathrm{ph}}\rho_{\mathrm{ss}}$ via its entropy $S(\rho_e)=-\Tr(\rho_e\ln\rho_e)$ and mixed-state quantum Fisher information $F_Q[\rho_e,\eta^z]$~\cite{Braunstein1994PRL,Pezze2018RMP,SM} confirms that $S(\rho_e)$ ($N=64$) jumps abruptly from near zero (a pure collective electronic state) to a high-entropy mixed plateau across $F_c$, accompanied by a critical QFI peak exceeding the standard quantum limit ($F_Q/N>1$) just below $F_c$ [Fig.~\ref{fig:open_system}(a), inset].

This control persists under finite mismatch in the large-$U$ prethermal regime. Figure~\ref{fig:open_system}(b) simulates an interacting 2D $3\times 4$ lattice ($N=12, \delta t=0.12\,t_0, U=6\,t_0$) in the translation-reduced single-doublon sector~\cite{SM}, projecting trajectories onto rung $M=n_e+n_p$ versus imbalance $n_e-n_p$ ($n_e=\langle\eta^z+N/2\rangle$,  $n_p=\langle a^\dagger a\rangle$) over the normalized bright steady-state Fock distribution $f/f_{\max}$. While closed dynamics ($M=8$) oscillates horizontally and pure loss ($F=0$) spirals to $\ket{\mathbf{v},0}$, resonant driving selects two nonthermal steady states: a dark spiral ($F=0.36g$) approaching the $n_p\approx 0$ boundary to store excitons with minimal photons, and a bright spiral ($F=0.54g$) crossing the Pauli boundary ($n_e=N$) into the photon-excess region (star). Throughout both runs, the Mott gap keeps $\langle P_{\mathcal{S}}\rangle(t)$ close to unity [Fig.~\ref{fig:open_system}(b), inset].

Figure~\ref{fig:open_system}(c) combines electrical and optical probes on the 2D $3\times 4$ lattice ($N=12, \delta t=0.12\,t_0$) to separate shared scar confinement from internal coherence. Defining the $x$-direction charge current $J_{\mathrm{ch}} = i\sum_{\mathbf{r}} (t_c c_{\mathbf{r}+\hat{\mathbf{x}}}^\dagger c_{\mathbf{r}} + t_v v_{\mathbf{r}+\hat{\mathbf{x}}}^\dagger v_{\mathbf{r}} - \mathrm{H.c.})$, we evaluate the charge current-current spectral function of $\rho_e$,
\begin{equation}
    C_{\mathrm{ch}}(\omega) = \frac{1}{\pi N}\operatorname{Re}\!\int_0^\infty\! dt\, e^{i\omega t}\Tr\!\big[\rho_e\, J_{\mathrm{ch}}(t)J_{\mathrm{ch}}(0)\big],
    \label{eq:cond_def}
\end{equation}
where $J_{\mathrm{ch}}(t)=e^{iH_f t}J_{\mathrm{ch}}e^{-iH_f t}$ evolves under the purely fermionic part $H_f$ of Eq.~\eqref{eq:H_total} to probe intrinsic fermionic charge-current fluctuations on $\rho_e$ (distinct from the full driven-cavity optical response). At $\delta t=0$, both the kinetic operator ($T P_{\mathcal{S}}=0$) and charge current ($J_{\mathrm{ch}} P_{\mathcal{S}}=0$) annihilate $\mathcal{S}$ identically~\cite{SM}, forcing linear charge response to vanish identically on $\mathcal{S}$. At finite mismatch ($\delta t=0.12\,t_0, U=6\,t_0$), $C_{\mathrm{ch}}(\omega)$ directly diagnoses doublon-assisted charge leakage out of this insulating sector: both the dark ($0.36g$) and bright ($0.54g$) steady states are suppressed by over an order of magnitude below the energy-matched thermal bulk $\rho_{\mathrm{th}}$ [Fig.~\ref{fig:open_system}(c), inset; SM~\cite{SM}], confirming their shared confinement inside $\mathcal{S}$. Optically, switching off the pump ($F\to 0$ at $t_{\mathrm{off}}$) resolves their contrast: because the dark steady state is a unique pure coherent state [$S(\rho_e)\approx 0$], its stored excitons discharge as a superradiant flash and damped oscillation matching the ideal $\delta t=0$ scar. Conversely, the bright steady state is a high-entropy mixed state across $\mathcal{S}$ and decays monotonically without oscillation, similar to the full-Hilbert melted bulk ($U=2\,t_0, F=0.36g$) where lost dark-state interference elevates the pre-switch-off photon population. Doublon-truncation convergence (2D $3\times 3$, $N=9$), $\kappa/g$ sweeps (2D $3\times 4$, $N=12$), and 2D finite-size scaling benchmarks are summarized in SM~\cite{SM}.

\textit{Conclusions and outlook.---}We have established projector-free quantum many-body polaritonic scars stabilized by band-matched kinetic interference and zero-doublon confinement. Unlike single-generator scar towers, our framework embeds an extensive Pauli-blocked light--matter triangle inside a chaotic Mott--Hubbard bulk, stabilized against band-mass mismatch and disorder by a Mott-gapped prethermal regime. Exact Liouvillian invariance under coherent pumping and cavity loss enables nonthermal state preparation in a dissipative cavity, where charge-current spectroscopy verifies shared scar confinement across dark and bright steady states while pump-off emission optically resolves their purity and coherence.

For solid-state realization, the uniform branch ($\mathbf{Q}=0, t_c=+t_v$) maps naturally onto equal-mass correlated bilayers such as twisted TMD moir\'e homobilayers in THz microcavities~\cite{Wu2018PRL,Regan2020Nature,Tang2020Nature,Ma2021Nat,Schlawin2022}, whereas the staggered branch ($\mathbf{Q}=\boldsymbol{\pi}, t_c=-t_v$) maps onto patterned gapped bilayer graphene in hBN hyperbolic-phonon-polariton nanocavities~\cite{Dai2014Science,Forsythe2018NatNano,BarconsRuiz2022NatMat}, with $\kappa=0.35g$ well within demonstrated quality factors~\cite{SM}. Programmable ultracold-fermion optical cavities~\cite{Roux2020,Mivehvar2021} and dual-rail circuit quantum electrodynamics arrays~\cite{Blais2021,Zhang2023NatPhys,Dong2023SciAdv} offer immediate near-term testbeds for scar-triangle tomography and superradiant-flash verification. Overall, these results illustrate how coupling a correlated lattice to a single quantized cavity mode can support a closed, optically accessible nonthermal subspace beyond the ground state. Future work could extend this construction to multiple cavity modes, topological or narrow moir\'e bands, and examine whether the sharp change near the drive threshold $F_c$ can be useful for dissipative sensing.

\emph{Acknowledgments.---}Z.~G., Y.~Z., and L.~Y. were supported by the National Natural Science Foundation of China (Grants Nos.~12375021 and 12247101), the Zhejiang Provincial Natural Science Foundation of China (Grant No.~LD25A050002), and the National Key Research and Development Program of China (Grant No.~2022YFA1404203). K.~C. acknowledges support from the Strategic Priority Research Program of the Chinese Academy of Sciences (Grants Nos.~XDB28000000 and XDB0460000), the NSFC under Grants Nos.~92265203 and 12488101, and the Innovation Program for Quantum Science and Technology under Grant No.~2024ZD0300104.

\bibliography{refs_scar}

\clearpage
\onecolumngrid
\begin{center}
\textbf{\large Supplemental Material for\\``Polaritonic Many-Body Scars in an Interacting Fermion Lattice''}
\end{center}
\vspace{0.25cm}
\twocolumngrid
\renewcommand{\dbltopfraction}{0.92} \renewcommand{\dblfloatpagefraction}{0.88} \setcounter{dbltopnumber}{2}

\setcounter{section}{0}
\setcounter{secnumdepth}{2}
\renewcommand{\thesection}{\Alph{section}}
\renewcommand{\theHsection}{\Alph{section}}
\renewcommand{\thesubsection}{\Alph{section}.\arabic{subsection}}
\renewcommand{\theHsubsection}{\Alph{section}.\arabic{subsection}}
\renewcommand{\thefigure}{S\arabic{figure}}
\renewcommand{\theHfigure}{S\arabic{figure}}
\setcounter{figure}{0}
\renewcommand{\thetable}{S\arabic{table}}
\renewcommand{\theHtable}{S\arabic{table}}
\setcounter{table}{0}
\numberwithin{equation}{section}
\renewcommand{\theequation}{\Alph{section}\arabic{equation}}
\renewcommand{\theHequation}{\Alph{section}\arabic{equation}}

\section{Model and Exact Scar Decoupling}
\label{sm:decoupling}

\subsection{Default Parameters and Model Structure}

Unless stated otherwise, all numerical calculations for Eq.~\eqref{eq:H_total} use the default dimensionless parameters $t_0=1.0$, $E_g=\omega_c=1.6\,t_0$ (zero cavity detuning $\Delta_{\mathrm{c}}=E_g-\omega_c=0$), $g=0.55\,t_0$, $V=-0.45\,t_0$, $W_1=1.1\,t_0$, $W_1'=-0.45\,t_0$, $W_c=0.55\,t_0$, and $W_v=0.25\,t_0$, with small-$U$ chaotic reference $U=1.4\,t_0$ and large-$U$ reference $U=4.0\,t_0$ (or $6.0\,t_0$ in 2D driven calculations). Throughout, $D_{\mathbf{r}}=n_{\mathbf{r},c}n_{\mathbf{r},v}$ denotes the on-site doublon operator, $D=\frac{1}{N}\sum_{\mathbf{r}}D_{\mathbf{r}}$ is the average doublon density, and $\hat{N}_D=\sum_{\mathbf{r}}D_{\mathbf{r}}$ is the total doublon number. Unlike multi-site Shiraishi--Mori projectors~\cite{Shiraishi2017}, $D_{\mathbf{r}}$ is a standard on-site Hubbard interaction. The correlated hopping and density-dependent shift terms in $H_{\mathrm{DH}}$ (of the Hirsch bond-charge type~\cite{Hirsch1989PhysicaC}) break residual global $\mathrm{SU}(2)$ and spatial symmetries in the $D_{\mathbf{r}}\neq 0$ bulk $\mathcal{B}$ so that the bulk spectrum is chaotic, while vanishing identically on the zero-doublon subspace $\mathcal{S}_0$. The simulations are calculated in the uniform branch $\mathbf{Q}=0$, which holds on arbitrary graphs and maps unitarily to $\mathbf{Q}=\boldsymbol{\pi}$ on bipartite lattices.

\subsection{Kinetic Interference on Bonds and Zero-Doublon Uniqueness}

Consider a finite connected graph $G=(V,E)$ of $N$ sites with unimodular cavity mode amplitudes $|\xi_{\mathbf{r}}|=1$. From the fermionic anticommutation relations $\{c_{\mathbf{r}},c_{\mathbf{r}'}^\dagger\}=\{v_{\mathbf{r}},v_{\mathbf{r}'}^\dagger\}=\delta_{\mathbf{r}\mathbf{r}'}$ and $\{c_{\mathbf{r}},v_{\mathbf{r}'}^\dagger\}=0$, the collective exciton operators $\eta^+=\sum_{\mathbf{r}}\xi_{\mathbf{r}}c_{\mathbf{r}}^\dagger v_{\mathbf{r}}$, $\eta^-=(\eta^+)^\dagger$, and $\eta^z=\frac{1}{2}\sum_{\mathbf{r}}(n_{\mathbf{r},c}-n_{\mathbf{r},v})$ form an $\mathrm{SU}(2)$ algebra: $[\eta^+,\eta^-]=\sum_{\mathbf{r}}|\xi_{\mathbf{r}}|^2(n_{\mathbf{r},c}-n_{\mathbf{r},v})=2\eta^z$ and $[\eta^z,\eta^\pm]=\pm\eta^\pm$. On any directed bond $\langle\mathbf{r},\mathbf{r}'\rangle\in E$, direct evaluation gives
\begin{align}
    \big[c_{\mathbf{r}}^\dagger c_{\mathbf{r}'},\, \eta^+\big] &= \sum_{\mathbf{r}''}\xi_{\mathbf{r}''}\big[c_{\mathbf{r}}^\dagger c_{\mathbf{r}'},c_{\mathbf{r}''}^\dagger v_{\mathbf{r}''}\big] = +\xi_{\mathbf{r}'} c_{\mathbf{r}}^\dagger v_{\mathbf{r}'}, \label{eq:sm_cc}\\
    \big[v_{\mathbf{r}}^\dagger v_{\mathbf{r}'},\, \eta^+\big] &= \sum_{\mathbf{r}''}\xi_{\mathbf{r}''}\big[v_{\mathbf{r}}^\dagger v_{\mathbf{r}'},c_{\mathbf{r}''}^\dagger v_{\mathbf{r}''}\big] = -\xi_{\mathbf{r}} c_{\mathbf{r}}^\dagger v_{\mathbf{r}'}. \label{eq:sm_vv}
\end{align}
For band hoppings $t_{c,\mathbf{r}\mathbf{r}'}$ and $t_{v,\mathbf{r}\mathbf{r}'}$, we obtain $[t_{c,\mathbf{r}\mathbf{r}'}c_{\mathbf{r}}^\dagger c_{\mathbf{r}'}+t_{v,\mathbf{r}\mathbf{r}'}v_{\mathbf{r}}^\dagger v_{\mathbf{r}'},\eta^+]=(\xi_{\mathbf{r}'}t_{c,\mathbf{r}\mathbf{r}'}-\xi_{\mathbf{r}}t_{v,\mathbf{r}\mathbf{r}'})c_{\mathbf{r}}^\dagger v_{\mathbf{r}'}$. The two hopping amplitudes therefore cancel on every bond if and only if
\begin{equation}
    t_{v,\mathbf{r}\mathbf{r}'} = (\xi_{\mathbf{r}}^*\xi_{\mathbf{r}'})\,t_{c,\mathbf{r}\mathbf{r}'}.
    \label{eq:sm_bond_match}
\end{equation}
On a translationally invariant lattice with cavity wavevector $\mathbf{Q}$ ($\xi_{\mathbf{r}}=e^{i\mathbf{Q}\cdot\mathbf{r}}$), transforming to momentum space gives $\eta^+=\sum_{\mathbf{k}}c_{\mathbf{k}+\mathbf{Q}}^\dagger v_{\mathbf{k}}$ and
\begin{equation}
    [T,\eta^+] = \sum_{\mathbf{k}}\big[\varepsilon_c(\mathbf{k}+\mathbf{Q}) - \varepsilon_v(\mathbf{k})\big] c_{\mathbf{k}+\mathbf{Q}}^\dagger v_{\mathbf{k}} = 0,
    \label{eq:sm_kspace_comm}
\end{equation}
which yields the band-matching condition Eq.~\eqref{eq:matching} of the Main Text. For real hoppings, the uniform branch ($\mathbf{Q}=0, \xi_{\mathbf{r}}\equiv +1, t_c=+t_v$) does not require a bipartite lattice and holds on any connected graph, including 2D triangular moir\'e lattices (checked by exact diagonalization up to $4\times 4, N=16$, where the bulk gives $\langle r\rangle=0.528$). On a bipartite graph, the local unitary transformation $v_{\mathbf{r}}\mapsto\xi_{\mathbf{r}}v_{\mathbf{r}}$ maps the uniform branch onto the staggered branch ($\mathbf{Q}=\boldsymbol{\pi}, t_c=-t_v$).

To show that $\ker(T)\cap\ker(\hat{N}_D)=\mathcal{S}_0$, we write a general $n$-exciton state in the zero-doublon sector ($n_{\mathbf{r}}=1, D_{\mathbf{r}}=0$) as $\ket{\psi}=\sum_{|S|=n}\psi(S)\prod_{\mathbf{r}\in S}(c_{\mathbf{r}}^\dagger v_{\mathbf{r}})\ket{\mathbf{v}}$, where $S\subset V$ lists the $n$ sites occupied by a $c$ fermion. Acting with $T$ on a bond $\langle\mathbf{r},\mathbf{r}'\rangle\in E$ with $\mathbf{r}\in S$ and $\mathbf{r}'\notin S$ creates a single-doublon/single-holon state $\ket{D_{\mathbf{r}},H_{\mathbf{r}'};S\setminus\{\mathbf{r}\}}$ via two paths: a $v$-hop from $\mathbf{r}'$ to $\mathbf{r}$ acting on $S$, and a $c$-hop from $\mathbf{r}'$ to $\mathbf{r}$ acting on $S_{\mathbf{r}\leftrightarrow\mathbf{r}'}=(S\setminus\{\mathbf{r}\})\cup\{\mathbf{r}'\}$. Including the fermionic sign $\{c_{\mathbf{r}}^\dagger,v_{\mathbf{r}}^\dagger\}=0$, vanishing of the amplitude on $\ket{D_{\mathbf{r}},H_{\mathbf{r}'};S\setminus\{\mathbf{r}\}}$ requires $t_{v,\mathbf{r}\mathbf{r}'}\psi(S)=t_{c,\mathbf{r}\mathbf{r}'}\psi(S_{\mathbf{r}\leftrightarrow\mathbf{r}'})$, so $\psi(S_{\mathbf{r}\leftrightarrow\mathbf{r}'})=(\xi_{\mathbf{r}}^*\xi_{\mathbf{r}'})\psi(S)$ by Eq.~\eqref{eq:sm_bond_match}. Because the product of $\xi_{\mathbf{r}}^*\xi_{\mathbf{r}'}$ around any closed loop is unity and $G$ is connected, this fixes $\psi(S)\propto\prod_{\mathbf{r}\in S}\xi_{\mathbf{r}}$, i.e., $\ket{\psi}\propto(\eta^+)^n\ket{\mathbf{v}}$. Since every state in $\mathcal{S}_0=\mathrm{span}\{\ket{\Psi_n}\}_{n=0}^N$ satisfies $n_{\mathbf{r}}=1$ and $D_{\mathbf{r}}=0$, both $H_{\mathrm{C}}$ and $H_{\mathrm{DH}}$ vanish identically on $\mathcal{S}_0$ (using $c_{\mathbf{r}'}n_{\mathbf{r}',v}=c_{\mathbf{r}'}D_{\mathbf{r}'}$ and $v_{\mathbf{r}'}n_{\mathbf{r}',c}=v_{\mathbf{r}'}D_{\mathbf{r}'}$), while common-mode disorder $\sum_{\mathbf{r}}\mu_{\mathbf{r}}n_{\mathbf{r}}$ reduces to a constant shift $\sum_{\mathbf{r}}\mu_{\mathbf{r}}$. Because $\eta^\pm$ preserve $\mathcal{S}_0$ and the photon operators commute with $P_{\mathcal{S}_0}\otimes\mathbb{I}_{\mathrm{ph}}$, the light--matter subspace $\mathcal{S}=\mathcal{S}_0\otimes\mathcal{S}_{\mathrm{ph}}$ with projector $P_{\mathcal{S}}=P_{\mathcal{S}_0}\otimes\mathbb{I}_{\mathrm{ph}}$ decouples exactly: $(1-P_{\mathcal{S}})HP_{\mathcal{S}}=0$.

\subsection{Shiba Duality}

The difference between polaritonic scars and $\eta$-pairing states is made transparent by applying the partial particle--hole (Shiba) transformation~\cite{Shiba1972PTP} $v_{\mathbf{r}}\mapsto d_{\mathbf{r}}^\dagger$ to the fermionic sector in the staggered branch ($\mathbf{Q}=\boldsymbol{\pi}$). Under this map, the charge-neutral exciton operator becomes Yang's charge-$2e$ pairing operator, $\eta^+=\sum_{\mathbf{r}}\xi_{\mathbf{r}}c_{\mathbf{r}}^\dagger v_{\mathbf{r}}\mapsto\sum_{\mathbf{r}}\xi_{\mathbf{r}}c_{\mathbf{r}}^\dagger d_{\mathbf{r}}^\dagger=\eta_{\mathrm{pair}}^+$, the repulsive Hubbard term changes sign, $U\sum_{\mathbf{r}}D_{\mathbf{r}}\mapsto -U\sum_{\mathbf{r}}n_{\mathbf{r},c}n_{\mathbf{r},d}+U\hat{N}_c$, and common-mode scalar disorder becomes a staggered Zeeman field, $\sum_{\mathbf{r}}\mu_{\mathbf{r}}n_{\mathbf{r}}\mapsto \sum_{\mathbf{r}}\mu_{\mathbf{r}}(n_{\mathbf{r},c}-n_{\mathbf{r},d}+1)$. Because the excitons are charge-neutral, repulsive $U>0$ stabilizes $\mathcal{S}_0$, linear dipole coupling $a\eta^+$ conserves total charge, common-mode disorder leaves $\mathcal{S}$ invariant, and the uniform branch ($\mathbf{Q}=0$) removes the need for a bipartite lattice. 

Explicitly, treating $(c_{\mathbf{r}}, d_{\mathbf{r}})$ as an effective spin $(\uparrow, \downarrow)$, the band-matched kinetic term ($t_c = -t_v = t_0$) maps to standard species-symmetric hopping $-t_0\sum_{\langle\mathbf{r},\mathbf{r}'\rangle}\sum_{\alpha=c,d}(\alpha_{\mathbf{r}}^\dagger \alpha_{\mathbf{r}'} + \mathrm{H.c.})$, while the $\mathrm{SU}(2)$-breaking interactions translate into extended-Hubbard terms (e.g., Hirsch correlated hopping~\cite{Hirsch1989PhysicaC}) that break the global $\eta$-$\mathrm{SU}(2)$ symmetry yet annihilate the $\eta$-pairing tower. Under the same map, half filling ($N_f = N$) becomes the spin-balanced sector ($\hat{N}_c = \hat{N}_d$), zero-doublon confinement ($n_{\mathbf{r}} = 1$) excludes singly occupied sites ($n_{\mathbf{r},c} = n_{\mathbf{r},d}$), and the reference state maps to the vacuum, $|\mathbf{v},0\rangle \mapsto |\emptyset,0\rangle$. Including the bosonic mode, the full two-dimensional manifold translates to $\mathcal{S}_{\mathrm{dual}} = \mathrm{span}\{(\eta_{\mathrm{pair}}^+)^{n_e}(a^\dagger)^{n_p}|\emptyset,0\rangle\}$ ($0 \le n_e \le N$, $n_p \ge 0$) with conserved $\hat{M} = \frac{1}{2}(\hat{N}_c + \hat{N}_d) + a^\dagger a$, while the dipole coupling maps to a global pair-converting term $\propto (a\eta_{\mathrm{pair}}^+ + a^\dagger \eta_{\mathrm{pair}}^-)$ that changes the dual fermion number $\hat{N}_c + \hat{N}_d$ by $\pm 2$.

\section{Product Eigenstates and Spectral Diagnostics}
\label{sm:spectrum}

\subsection{Distinct-Root Product Proof and Pauli-Blocking Obstruction}

Within a conserved total-excitation sector $\Lambda=(\eta^z+N/2)+a^\dagger a=M$, the orthonormal scar basis states $\ket{\Phi_n^{(M)}}=\ket{\Psi_n}\otimes\ket{M-n}_{\mathrm{ph}}$ ($n=0,\dots,d_M-1$, $d_M=\min(M,N)+1$) are generated from the filled valence vacuum $\ket{\mathbf{v},0}$ via $(\eta^+)^n\ket{\mathbf{v}}=\sqrt{N!\,n!/(N-n)!}\,\ket{\Psi_n}$ and $(a^\dagger)^{M-n}\ket{0}_{\mathrm{ph}}=\sqrt{(M-n)!}\,\ket{M-n}_{\mathrm{ph}}$, yielding
\begin{align}
    (\eta^+)^n(a^\dagger)^{M-n}\ket{\mathbf{v},0} &= \mathcal{N}_{n,M}^{-1}\ket{\Phi_n^{(M)}}, \nonumber\\
    \mathcal{N}_{n,M}^{-1} &= \sqrt{\frac{N!\,n!\,(M-n)!}{(N-n)!}}.
    \label{eq:sm_norm}
\end{align}
The projected Hamiltonian $H_{\mathcal{S}}^{(M)}$ forms an irreducible real symmetric tridiagonal matrix with diagonal entries $E_0+n\Delta_{\mathrm{c}}$ ($E_0=M\omega_c-\frac{N}{2}E_g$) and strictly positive off-diagonal elements $J_n^{(M)}=\frac{g}{\sqrt{N}}\sqrt{(n+1)(M-n)(N-n)}$ [Eq.~\eqref{eq:Jn_TC}]. Irreducibility forces every eigenstate $\ket{\mathcal{S}_\alpha^{(M)}}=\sum_{n=0}^{d_M-1}c_{\alpha,n}\ket{\Phi_n^{(M)}}$ to have nonvanishing endpoints $c_{\alpha,0}, c_{\alpha,d_M-1}\neq 0$. Defining $b_{\alpha,n}=c_{\alpha,n}\mathcal{N}_{n,M}\in\mathbb{R}$ and using $[\eta^+,a^\dagger]=0$ casts each eigenstate into
\begin{align}
    \ket{\mathcal{S}_\alpha^{(M)}} &= (a^\dagger)^{\max(0,M-N)} \nonumber\\
    &\quad \times \sum_{n=0}^{d_M-1} b_{\alpha,n}(\eta^+)^n(a^\dagger)^{d_M-1-n}\ket{\mathbf{v},0}.
    \label{eq:sm_poly}
\end{align}
Because the sum is a real homogeneous polynomial of exact degree $\min(M,N)$ with nonzero leading and constant coefficients, the fundamental theorem of algebra factorizes it over $\mathbb{C}$ into Eq.~\eqref{eq:scar_product} of the Main Text, with nonzero complex roots $\{\lambda_{\alpha,k}\}$ appearing as real numbers and complex-conjugate pairs.

To demonstrate explicitly that fermionic Pauli blocking forbids collapsing any multi-excitation scar ($M,N\ge 2$) into a single-operator power $(\mu a^\dagger+\lambda\eta^+)^M\ket{\mathbf{v},0}$, note that $c_{\alpha,0},c_{\alpha,d_M-1}\neq 0$ rules out both $\mu=0$ and $\lambda=0$, allowing us to normalize $\mu=1$ with $\lambda\neq 0$. Applying the binomial expansion $(a^\dagger+\lambda\eta^+)^M\ket{\mathbf{v},0}=\sum_{n=0}^{d_M-1}\binom{M}{n}\lambda^n\mathcal{N}_{n,M}^{-1}\ket{\Phi_n^{(M)}}$ fixes the exact adjacent amplitude ratios
\begin{align}
    \frac{c_{n+1}}{c_n} &= \lambda\sqrt{\frac{(N-n)(M-n)}{n+1}}, \nonumber\\
    \frac{c_{n-1}}{c_n} &= \lambda^{-1}\sqrt{\frac{n}{(N-n+1)(M-n+1)}}.
    \label{eq:sm_ratios}
\end{align}
Substituting Eq.~\eqref{eq:sm_ratios} into the tridiagonal eigenvalue condition $J_{n-1}^{(M)}c_{n-1}+(E_0+n\Delta_{\mathrm{c}})c_n+J_n^{(M)}c_{n+1}=Ec_n$ and dividing by $c_n\neq 0$ cancels all square roots identically, leaving the quadratic identity in $n$:
\begin{align}
    &\frac{g\lambda}{\sqrt{N}}\,n^2 + \left[\Delta_{\mathrm{c}} + \frac{g}{\sqrt{N}}\big(\lambda^{-1}-\lambda(N+M)\big)\right]\!n \nonumber\\
    &\qquad + \frac{g\lambda}{\sqrt{N}}NM = E - E_0.
    \label{eq:sm_pauli_quad}
\end{align}
Whenever $M,N\ge 2$, the index $n$ assumes at least three distinct values ($n=0,1,2$). Because $g\lambda/\sqrt{N}\neq 0$, the quadratic Pauli-blocking term $(g\lambda/\sqrt{N})n^2$ has nonvanishing second finite difference $2g\lambda/\sqrt{N}$ and cannot equal the $n$-independent right-hand side $E-E_0$. (For $M>N\ge 2$, testing $(a^\dagger)^{M-N}(a^\dagger+\lambda\eta^+)^N\ket{\mathbf{v},0}$ similarly yields a non-constant rational function of $n$.) Only in the dilute bosonic limit $N\to\infty$ at fixed $M$, after rescaling to $\tilde{\lambda}=\sqrt{N}\lambda$, does the quadratic coefficient $g\tilde{\lambda}/N$ vanish, whereupon setting the linear coefficient to zero recovers the two noninteracting polariton normal modes $\tilde{\lambda}_\pm=(\Delta_{\mathrm{c}}\pm\sqrt{\Delta_{\mathrm{c}}^2+4g^2})/(2g)$.

\subsection{Exact Hypergeometric Spatial Entanglement Bound}

Partitioning an even-$N$ lattice into equal spatial halves $A$ and $B$ ($N_A=N_B=N/2$) and grouping the cavity mode with $A$, we diagnose eigenstate and dynamical entanglement through the von Neumann entropy $S_B=-\Tr(\rho_B\ln\rho_B)$ of $\rho_B=\Tr_{A\cup\mathrm{ph}}\ket{\psi}\bra{\psi}$ [Fig.~\ref{fig:eth_spectrum}(a) and Fig.~\ref{fig:nonlinear_dynamics}(b)]. Inside $\mathcal{S}_0$, splitting $\eta^+=\eta_A^+ + \eta_B^+$ and expanding $(\eta_A^+ + \eta_B^+)^n\ket{\mathbf{v}}$ binomially decomposes every collective Dicke state $\ket{\Psi_n}$ into orthonormal subsystem Dicke states $\ket{\Psi_{n_A}}_A\otimes\ket{\Psi_{n_B}}_B$ ($n_A+n_B=n$) with exact hypergeometric Clebsch--Gordan weights:
\begin{equation}
    \ket{\Psi_n} = \sum_{n_B=0}^{\min(n,N/2)} \sqrt{\frac{\binom{N/2}{n-n_B}\binom{N/2}{n_B}}{\binom{N}{n}}}\,\ket{\Psi_{n-n_B}}_A\otimes\ket{\Psi_{n_B}}_B.
    \label{eq:sm_hypergeom}
\end{equation}
For any state $\ket{\psi}=\sum_{n=0}^{d_M-1}c_n\ket{\Psi_n}\otimes\ket{M-n}_{\mathrm{ph}}\in\mathcal{S}^{(M)}$, simultaneous orthogonality of the photon states $\ket{M-n}_{\mathrm{ph}}$ and $A$-subsystem states $\ket{\Psi_{n-n_B}}_A$ eliminates all off-diagonal coherences in $\rho_B$, leaving $\rho_B$ strictly diagonal in $n_B\in\{0,\dots,\min(M,N/2)\}$ with exact eigenvalues
\begin{equation}
    \lambda(n_B) = \sum_{n=n_B}^{d_M-1} |c_n|^2\,\frac{\binom{N/2}{n-n_B}\binom{N/2}{n_B}}{\binom{N}{n}}.
    \label{eq:sm_rhoB_eigs}
\end{equation}
Because $\rho_B$ has at most $\min(M,N/2)+1\le N+1$ nonzero eigenvalues (the upper bound $N+1$ holds for any bipartition size $N_B$), every scar eigenstate and every trajectory inside $\mathcal{S}$ satisfies
\begin{equation}
    S_B \le \ln\big(\min(M,N/2)+1\big) < \ln(N+1),
    \label{eq:sm_SB_bound}
\end{equation}
which rules out volume-law thermalization even at saturation $M=N$ (for example, $S_{\max}=2.50<\ln 25=3.22$ at $N=24$ in Fig.~\ref{fig:nonlinear_dynamics}(b)). At fixed excitation density $m=M/N=1/2$, the hypergeometric weights in Eq.~\eqref{eq:sm_rhoB_eigs} approach a Gaussian of variance $\sigma_{n_B}^2=\frac{1}{4}\frac{n(N-n)}{N-1}\propto N$, giving logarithmic scaling $S_B\simeq \frac{1}{2}\ln N + \mathcal{O}(1)$ in contrast to the volume-law scaling $\bar{S}_B\propto N$ of the ETH bulk~\cite{Page1993PRL}. At fixed finite $M$ (such as $M=3$), the hypergeometric distribution converges for $N\gg M$ to a size-independent binomial distribution of variance $M/4$, so the scar entropy saturates to an area-law plateau [Fig.~\ref{fig:eth_spectrum}(a), inset].

\subsection{GOE Level Statistics, Cavity--Matter Entanglement, and Closed-System QFI}

\begin{figure*}[t]
    \centering
    \includegraphics[width=0.84\textwidth]{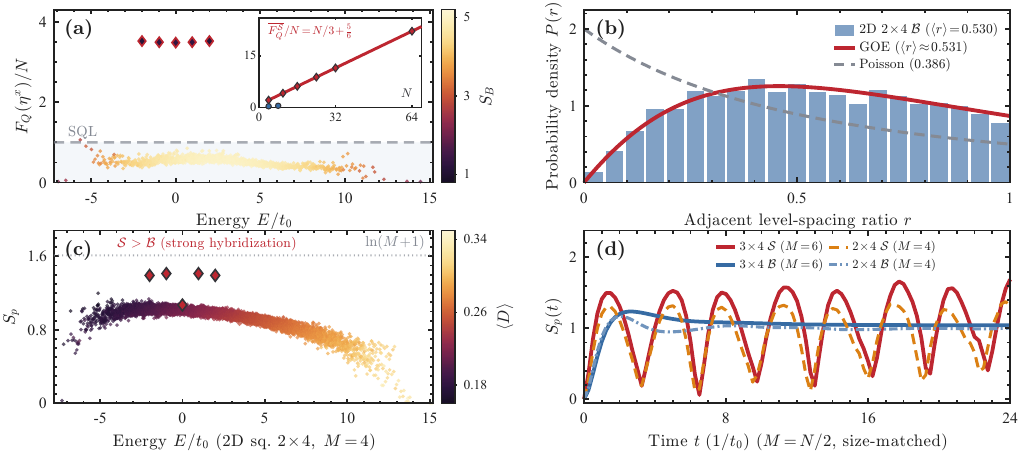}
    \caption{Spectral diagnostics and cavity--matter entanglement ($U=1.4\,t_0$). (a) Joint $(E/t_0, F_Q(\eta^x)/N)$ distribution colored by $S_B$ ($N=8, M=4$); inset confirms exact Heisenberg scaling $\overline{F_Q^{\mathcal{S}}}/N=N/3+5/6$ up to $N=64$ vs.\ bulk below SQL. (b) 2D ($2\times 4, M=4$) bulk level-spacing ratio $P(r)$ matching Wigner--Dyson GOE ($\langle r\rangle=0.530$). (c) Exact cavity--matter entanglement $S_p$ vs.\ $E/t_0$ on 2D $2\times 4$ ($M=4$): scars lie \emph{above} the chaotic bulk. (d) Size-matched real-time $S_p(t)$ at $M=N/2$ on 2D $2\times 4$ ($M=4$) and full-Hilbert $3\times 4$ ($M=6$, $\mathcal{D}=1.78\times 10^6$): scar oscillation peaks grow with $N$ ($1.38\to 1.69$) and return to $0$ at each revival, while thermal states saturate to an $\mathcal{O}(1)$ plateau ($1.00\to 1.04$).}
    \label{fig:sm_spec_qfi}
\end{figure*}

To verify quantum chaos in the bulk complement $\mathcal{B}$, we compute the consecutive level-spacing ratios $r_j=\min(\delta_j,\delta_{j+1})/\max(\delta_j,\delta_{j+1})$ ($\delta_j=E_{j+1}-E_j$)~\cite{Oganesyan2007PRB,Atas2013PRL} in the symmetry-resolved spectrum of the 2D $2\times 4$ lattice ($M=4, U=1.4\,t_0$). The distribution $P(r)$ matches the Wigner--Dyson GOE result, with $\langle r\rangle=0.530$ [Fig.~\ref{fig:sm_spec_qfi}(b)], close to the GOE value $\langle r\rangle_{\mathrm{GOE}}\approx 0.5307$~\cite{Atas2013PRL}.

In addition to the spatial bipartition $S_B$, we also consider the light--matter cut ($\mathrm{cavity}\mid\mathrm{matter}$) separating the cavity mode from the fermionic lattice. Because $\{\ket{\Psi_n}\}$ and $\{\ket{M-n}_{\mathrm{ph}}\}$ are orthonormal, any state $\ket{\psi}=\sum_{n=0}^{d_M-1}c_n\ket{\Phi_n^{(M)}}\in\mathcal{S}^{(M)}$ is already in Schmidt form. Tracing out the fermions leaves a Fock-diagonal cavity density matrix $\rho_p=\Tr_f\ket{\psi}\bra{\psi}=\sum_{n=0}^{d_M-1}|c_n|^2\ket{M-n}\bra{M-n}_{\mathrm{ph}}$ ($\Lambda$ conservation also keeps $\rho_p$ diagonal in the photon Fock basis for bulk eigenstates), with entanglement entropy
\begin{equation}
    S_p = -\Tr(\rho_p\ln\rho_p) = -\sum_{n=0}^{d_M-1}|c_n|^2\ln|c_n|^2 \le \ln d_M.
    \label{eq:sm_Sp}
\end{equation}
Exact diagonalization on the 2D $2\times 4$ ($M=4$) lattice shows an inverted ordering for this cut [Fig.~\ref{fig:sm_spec_qfi}(c)]: whereas scars lie far below the thermal band in spatial entropy $S_B$, all five scars lie above the chaotic bulk in cavity--matter entanglement $S_p$ ($1.07$--$1.41$, approaching $\ln 5\approx 1.61$, compared to the bulk mean $0.928$ and maximum $1.198$). This happens because the large fermionic Hilbert space weights typical bulk states toward low-photon configurations, limiting light--matter entanglement, while polaritonic scars spread across all $M+1$ photon--exciton states. During real-time evolution at $M=N/2$, the oscillation peaks of $S_p(t)$ for the scars grow with system size ($1.38$ on $2\times 4$ to $1.69$ on $3\times 4$) and return to $0$ at each photon revival, whereas 2D thermal states saturate to a nearly size-independent $\mathcal{O}(1)$ value ($1.00$ on $2\times 4$ versus $1.04$ on $3\times 4$, $\mathcal{D}=1.78\times 10^6$) [Fig.~\ref{fig:sm_spec_qfi}(d)].

Finally, for the collective exciton polarization $\eta^x=\frac{1}{2}(\eta^++\eta^-)$, conservation of $\Lambda$ enforces $\langle\eta^x\rangle=0$, so the pure-state quantum Fisher information reduces to $F_Q[\ket{\psi},\eta^x]=4\bra{\psi}(\eta^x)^2\ket{\psi}$~\cite{Hauke2016NatPhys,Desaules2022PRB}. Inside $\mathcal{S}^{(M)}$, the terms $(\eta^\pm)^2$ shift $n\to n\pm 2$ without changing the photon number $M-n$, so photon Fock orthogonality removes all off-diagonal elements of $(\eta^x)^2$. Using $\eta^+\eta^-+\eta^-\eta^+=2[\hat{N}_c(N-\hat{N}_c)+N/2]$ on $\mathcal{S}_0$, each scar eigenstate gives
\begin{equation}
    \frac{F_Q[\ket{\mathcal{S}_\alpha^{(M)}},\eta^x]}{N} = \sum_{n=0}^{d_M-1}|c_{\alpha,n}|^2\left[\frac{2n(N-n)}{N}+1\right].
    \label{eq:sm_fq_indiv}
\end{equation}
Averaging over all $N/2+1$ eigenstates at $M=N/2$ with completeness $\sum_\alpha |c_{\alpha,n}|^2=1$ yields the Heisenberg-scaling mean $\overline{F_Q^{\mathcal{S}}}/N = \frac{1}{N(N/2+1)}\sum_{n=0}^{N/2}[2n(N-n)+N] = N/3 + 5/6$ for arbitrary $g$ and $\Delta_{\mathrm{c}}$. At resonance ($\Delta_{\mathrm{c}}=0$), every scar eigenstate stays within an $\mathcal{O}(1)$ window around $N/3+5/6$ up to $N=64$, well above bulk eigenstates below the standard quantum limit [Fig.~\ref{fig:sm_spec_qfi}(a)].

\section{Semiclassical Dynamics and Saturation Scaling}
\label{sm:dynamics}

\subsection{Exact Semiclassical Maxwell--Bloch Orbits}

In the resonant rotating frame ($\Delta_{\mathrm{c}}=0$), the Heisenberg equations inside $\mathcal{S}$ read $i\dot{a}=\frac{g}{\sqrt{N}}\eta^-$, $i\dot{\eta}^-=-\frac{2g}{\sqrt{N}}a\eta^z$, and $i\dot{\eta}^z=\frac{g}{\sqrt{N}}(a\eta^+-a^\dagger\eta^-)$. Introducing the intensive variables $\alpha=\langle a\rangle/\sqrt{N}$, $s^-=\langle\eta^-\rangle/N$, and $s^z=\langle\eta^z\rangle/N$, mean-field factorization becomes exact as $N\to\infty$ and closes these equations into the nonlinear Maxwell--Bloch system familiar from collective superradiance and Tavis--Cummings dynamics~\cite{Bonifacio1970PRA,Gross1982PhysRep,Cummings1983PRA}:
\begin{equation}
    i\dot{\alpha} = g s^-, \quad i\dot{s}^- = -2g\alpha s^z, \quad i\dot{s}^z = g(\alpha s^+ - \alpha^* s^-).
    \label{eq:sm_mb}
\end{equation}
This system preserves three exact first integrals: the excitation ratio $m=|\alpha|^2 + s^z + 1/2 = M/N$, the collective Bloch radius $|s^-|^2 + (s^z)^2 = 1/4$, and the interaction energy $E_{\mathrm{MB}}=g(\alpha s^+ + \alpha^* s^-)$. Writing the normalized exciton fraction as $x(t)=s^z(t)+1/2\in[0,1]$ yields $|\alpha|^2=m-x$ and $|s^-|^2=x(1-x)$. Initializing the system in the photon-seeded product state $\ket{\mathbf{v},M}$ sets $x(0)=0$ and $E_{\mathrm{MB}}=0$, forcing $\alpha s^+=-\alpha^* s^-$ to be purely imaginary so that $|\alpha s^+ - \alpha^* s^-|^2 = 4|\alpha|^2|s^-|^2$. Squaring the equation for $\dot{x}=\dot{s}^z$ collapses Eq.~\eqref{eq:sm_mb} onto a single anharmonic quadrature equation,
\begin{equation}
    \dot{x}^2 = 4g^2\,x(1-x)(m-x).
    \label{eq:sm_mb_ode}
\end{equation}

Direct elliptic integration of Eq.~\eqref{eq:sm_mb_ode} distinguishes three dynamical regimes matching Fig.~\ref{fig:nonlinear_dynamics}(a) and (c). Below saturation ($0<m<1$), the turning points lie at $x=0$ and $x=m$, and the substitution $x(t)=m\,\mathrm{sn}^2(gt\mid m)$ satisfies Eq.~\eqref{eq:sm_mb_ode} identically via $\frac{d}{du}\mathrm{sn}(u\mid m)=\mathrm{cn}(u\mid m)\mathrm{dn}(u\mid m)$. The normalized photon density therefore executes exact periodic Jacobi elliptic revivals, $\langle a^\dagger a(t)\rangle/M = 1 - \mathrm{sn}^2(gt\mid m) = \mathrm{cn}^2(gt\mid m)$, with classical revival period $T_{\mathrm{cl}}(m)=2\mathcal{K}(m)/g$, where $\mathcal{K}(m)=\int_0^{\pi/2}d\theta/\sqrt{1-m\sin^2\theta}$ is the complete elliptic integral of the first kind. Above saturation ($m>1$), the turning points swap to $x=0$ and the Pauli ceiling $x=1$; substituting $x(t)=\mathrm{sn}^2(\sqrt{m}\,gt\mid m^{-1})$ yields $\langle a^\dagger a(t)\rangle/M = 1 - m^{-1}\mathrm{sn}^2(\sqrt{m}\,gt\mid m^{-1}) = \mathrm{dn}^2(\sqrt{m}\,gt\mid m^{-1})$ with period $T_{\mathrm{cl}}(m)=2\mathcal{K}(m^{-1})/(g\sqrt{m})$, reflecting incomplete photon depletion capped by fermionic Pauli blocking. Right at saturation ($m=1, M=N$), $\mathcal{K}(m)\simeq\frac{1}{2}\ln(16/|1-m|)$ diverges logarithmically and $\mathrm{sn}(u\mid 1)=\tanh u$ collapses the classical trajectory onto the non-periodic separatrix
\begin{equation}
    x(t) = \tanh^2(gt) \;\Longrightarrow\; \frac{\langle a^\dagger a(t)\rangle}{N} = \mathrm{sech}^2(gt) \xrightarrow{t\to\infty} 0,
    \label{eq:sm_sech2}
\end{equation}
which approaches the unstable fully inverted saddle point ($x=1$) asymptotically with zero classical revival.

\subsection{Chiral Symmetry, Linear Collapse Time, and Logarithmic Burst Scaling}

\begin{figure*}[t]
    \centering
    \includegraphics[width=0.98\textwidth]{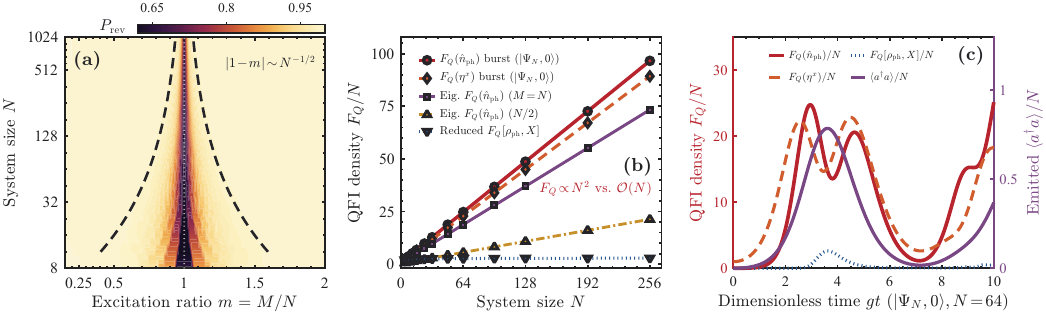}
    \caption{Finite-size revival-peak map and matter-excited photonic QFI. (a) Revival peak $P_{\mathrm{rev}}(m,N)=\langle a^\dagger a(T_1)\rangle/M$ ($N=8$--$1024$) separating periodic Jacobi revivals ($P_{\mathrm{rev}}\to 1$) from the narrow critical region $|1-m|\sim N^{-1/2}$ (dashed). (b) Heisenberg $N^2$ scaling of $F_Q/N$ up to $N=256$ for resonant eigenstates and superradiant bursts from $\ket{\Psi_N,0}$, contrasted with linear reduced quadrature QFI $F_Q[\rho_p,X]\propto N$. (c) Real-time emission from $\ket{\Psi_N,0}$ ($N=64$) showing the macroscopic photon burst ($\langle a^\dagger a\rangle/N\to 0.786$) and simultaneous growth of photonic and matter QFI.}
    \label{fig:sm_revival_qfi}
\end{figure*}

Although the Tavis--Cummings spectrum of $H_{\mathcal{S}}^{(M)}$ is globally anharmonic, finite-$N$ revivals converge as $1/N$ to exact periodic Maxwell--Bloch orbits for every $m\neq 1$. To derive this scaling, we index the eigenvalues $E(k)$ of $H_{\mathcal{S}}^{(M)}$ symmetrically by $k\in\{-\frac{d_M-1}{2},\dots,+\frac{d_M-1}{2}\}$. The photon-seeded state $\ket{\mathbf{v},M}$ sits at the spectral center $\langle H_{\mathcal{S}}\rangle=0$ with energy variance $\sigma_E^2=(J_0^{(M)})^2=m g^2 N$. Since the local level spacing around $E=0$ is $\omega_{\mathrm{cl}}=2\pi/T_{\mathrm{cl}}(m)\sim\mathcal{O}(g)$, the initial wavepacket populates only a narrow spectral window of width $\Delta k\sim\sigma_E/\omega_{\mathrm{cl}}\sim\sqrt{N}\ll N$. At resonance ($\Delta_{\mathrm{c}}=0$), $H_{\mathcal{S}}^{(M)}$ is purely off-diagonal and obeys exact chiral (sublattice) symmetry $\mathcal{C}H_{\mathcal{S}}^{(M)}\mathcal{C}^{-1}=-H_{\mathcal{S}}^{(M)}$ with $\mathcal{C}=\mathrm{diag}((-1)^n)$, enforcing $E(-k)=-E(k)$ identically. Expanding $E(k)$ around $k=0$ therefore eliminates every even-order dispersion term, in particular the leading quadratic curvature $\partial^2 E/\partial k^2\big|_0=0$:
\begin{equation}
    E(k) = \omega_{\mathrm{cl}}\,k + \frac{1}{6}\left.\frac{\partial^3 E}{\partial k^3}\right|_0 k^3 + \mathcal{O}\!\left(\frac{k^5}{N^4}\right).
    \label{eq:sm_E_taylor}
\end{equation}
From Bohr--Sommerfeld quantization of the action $I(E)=\frac{1}{2\pi}\oint p\,dx=k/N$, the classical period at energy $E$ expands in even powers as $T(E)=T_{\mathrm{cl}}(m)+c_2(m)E^2/(N^2 g^3)+\cdots$, with $c_2(m)\propto(1-m)^{-2}$ diverging at the $m=1$ separatrix. Differentiating $dE/dk=2\pi/[NT(E)]$ twice at $k=0$ gives $\partial^3 E/\partial k^3\big|_0\propto g/[(1-m)^2 N^2]$. Across the populated window $|k|\lesssim\Delta k\sim\sqrt{N}$, the local frequency spread scales inversely with $N$, $\Delta\omega\sim|\partial^3 E/\partial k^3|_0(\Delta k)^2\propto g/[(1-m)^2 N]$, delaying wavepacket dephasing linearly in system size:
\begin{equation}
    t_{\mathrm{col}} \sim \frac{1}{\Delta\omega} \propto \frac{(1-m)^2 N}{g}.
    \label{eq:sm_tcol}
\end{equation}
By contrast, nonzero detuning $\Delta_{\mathrm{c}}\neq 0$ breaks chiral symmetry so that $\partial^2 E/\partial k^2|_0\propto g/N\neq 0$, accelerating wavepacket collapse to $t_{\mathrm{col}}\sim\sqrt{N}/g$.

Right at saturation ($m=1$), linearizing Eq.~\eqref{eq:sm_mb_ode} around the unstable saddle $x=1$ gives $\dot{x}=2g(1-x)$, identifying the saddle-point Lyapunov exponent $\lambda_{\mathrm{Lyap}}=2g$. Finite-$N$ quantum fluctuations of width $\Delta x\sim N^{-1/2}$ displace the wavepacket off the separatrix, producing a logarithmic round-trip dwell time (analogous to the Ehrenfest delay of collective superradiance~\cite{Gross1982PhysRep})
\begin{equation}
    T_1(N)\big|_{m=1} \simeq 2\times\frac{1}{2g}\ln(N^{1/2}) + \frac{c_0}{g} = \frac{1}{2g}\ln N + \frac{c_0}{g},
    \label{eq:sm_T1}
\end{equation}
with $c_0\approx 3.02$ confirmed across $N=8$--$1024$ [Fig.~\ref{fig:nonlinear_dynamics}(c), inset]. Matching the classical period $T_{\mathrm{cl}}(m)\simeq\frac{1}{g}\ln(16/|1-m|)$ to $T_1(N)$ gives the width $|1-m|\lesssim N^{-1/2}$ of the critical region mapped in the revival-peak diagram $P_{\mathrm{rev}}(m,N)=\langle a^\dagger a(T_1)\rangle/M$ [Fig.~\ref{fig:sm_revival_qfi}(a)]. At $m=1$, the burst peak approaches $\mathcal{O}(1)$ constants ($\approx 0.639$ starting from $\ket{\mathbf{v},N}$ and $\approx 0.786$ starting from the fully inverted matter state $\ket{\Psi_N,0}$).

\subsection{Photonic QFI and Matter-Excited Multiphoton Emission}

Because polaritonic scars hybridize excitons and photons inside $\mathcal{S}^{(M)}$, the photon-number operator $a^\dagger a$ also attains Heisenberg-scaled quantum Fisher information, $F_Q[\ket{\psi},a^\dagger a]=4\,\mathrm{Var}(a^\dagger a)=4\,\mathrm{Var}(n)$. Exact diagonalization up to $N=256$ gives $\overline{F_Q(a^\dagger a)}/N\simeq 0.082N+0.33$ at $M=N/2$ and $0.284N+0.62$ at $M=N$ [Fig.~\ref{fig:sm_revival_qfi}(b)]. Starting from the unentangled fully inverted matter state $\ket{\Psi_N,0}$ ($M=N$) produces a superradiant photon burst ($\langle a^\dagger a\rangle/N\to 0.786$) on the timescale $t\sim\frac{1}{2g}\ln N$, during which both photonic and matter QFI reach $N^2$ scaling ($F_Q(a^\dagger a)/N\simeq 0.375N+0.75$ and $F_Q(\eta^x)/N\simeq 0.347N$) [Fig.~\ref{fig:sm_revival_qfi}(b)--(c)]. In a closed single-mode cavity, tracing out the fermions leaves $\rho_p$ diagonal in the Fock basis with linear quadrature QFI $F_Q[\rho_p,X]/N\to 2.81$. In an open cavity ($\kappa>0$), however, Liouvillian invariance restricts the radiative decay to $\mathcal{S}$ down to the unique vacuum $\ket{\mathbf{v},0}$, transferring this collective coherence into a pure $M$-photon outgoing radiation wavepacket.

\section{Perturbation Theory and Mott Prethermalization}
\label{sm:mott}

\subsection{Perturbation Structure and Parameter-Free KPM--FGR Rate}

\begin{figure*}[t]
    \centering
    \includegraphics[width=0.84\textwidth]{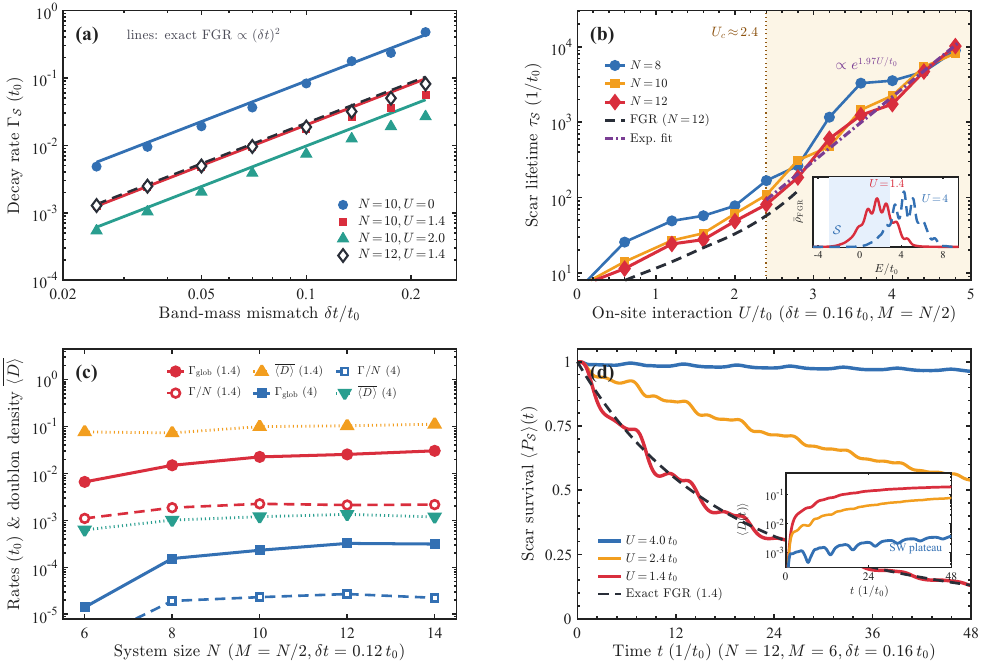}
    \caption{FGR and Mott prethermalization benchmarks in the untruncated $K=0$ sector at $M=N/2$ on 1D rings ($z=2$). (a) Decay rate $\Gamma_{\mathcal{S}}$ vs.\ $\delta t/t_0$ for $N=10$ ($U/t_0=0,1.4,2.0$) and $N=12$ ($U/t_0=1.4$) compared with parameter-free FGR $\propto(\delta t)^2$ (lines). (b) Scar lifetime $\tau_{\mathcal{S}}$ vs.\ $U/t_0$ at $\delta t=0.16\,t_0$ ($N=8,10,12$), crossing over at $U_c\approx 2.4\,t_0$ from FGR decay to exponential growth $\propto e^{1.97 U/t_0}$; inset shows $\bar{\rho}_{\mathrm{FGR}}(E)$ at $U=1.4\,t_0$ and $4\,t_0$ relative to the scar energy window $\mathcal{S}$. (c) System-size scaling ($N=6$--$14, \delta t=0.12\,t_0$, up to $\dim_{K=0}=1.85\times 10^6$) comparing the global rate $\Gamma_{\mathrm{glob}}$ with intensive $\Gamma/N$ and $\overline{\langle D\rangle}$, both flattening across $N=10$--$14$. (d) Real-time survival $\langle P_{\mathcal{S}}\rangle(t)$ on $N=12$ ($M=6, \delta t=0.16\,t_0$) compared with multi-state FGR at $U=1.4\,t_0$ (dashed) and the Mott prethermal plateau at $U=4\,t_0$; inset shows $\langle D(t)\rangle$ settling onto the virtual SW plateau.}
    \label{fig:sm_mott_fgr}
\end{figure*}

Breaking the band-matching condition Eq.~\eqref{eq:matching} with a band-mass mismatch $\delta t=t_c-t_v$ in the uniform branch ($t_c=t_0+\delta t/2$, $t_v=t_0-\delta t/2$; and $\delta t=t_c+t_v$ in the staggered branch) adds the kinetic perturbation
\begin{equation}
    V_{\mathrm{pert}} = -\frac{\delta t}{2}\sum_{\langle\mathbf{r},\mathbf{r}'\rangle}\big(c_{\mathbf{r}}^\dagger c_{\mathbf{r}'} - v_{\mathbf{r}}^\dagger v_{\mathbf{r}'} + \mathrm{H.c.}\big) \equiv \delta t\,\tilde{V}.
    \label{eq:sm_Vpert}
\end{equation}
Because $\tilde{V}$ has opposite signs on the $c$ and $v$ bands, the destructive interference of Eq.~\eqref{eq:sm_bond_match} turns into constructive interference on every occupied--unoccupied bond, creating a single doublon--holon pair when $\tilde{V}$ acts on $\mathcal{S}_0$. Thus first-order diagonal mixing vanishes identically ($P_{\mathcal{S}_0}\tilde{V}P_{\mathcal{S}_0}=0$) and $\tilde{V}\mathcal{S}_0\subset\mathcal{H}_f^{(1)}$ couples $\mathcal{S}_0$ only to the single-doublon continuum $\mathcal{H}_f^{(1)}$, which is centered near $U$ with threshold $U_c\approx 2.4\,t_0$ in 1D ($z=2$) and $U_c\approx 4.0\,t_0$ on the 2D square lattice ($z=4$, Fig.~\ref{fig:nonlinear_dynamics}(d)) due to the doubled kinetic bandwidth.

To measure scar stability in real time, we track the survival probability $\langle P_{\mathcal{S}}\rangle(t)=\Tr[P_{\mathcal{S}}\rho(t)]$, its time average $\bar{P}_{\mathcal{S}}=\frac{1}{T}\int_0^T dt\,\langle P_{\mathcal{S}}\rangle(t)$ ($T=40/t_0$), and the decay rate $\Gamma_{\mathcal{S}}=\tau_{\mathcal{S}}^{-1}$ obtained from exponential fits to $\langle P_{\mathcal{S}}\rangle(t)$. Expanding the initial state in eigenstates $\ket{\mathcal{S}_\alpha^{(M)}}$ of $H_0=H(\delta t=0)$ with energies $E_\alpha$ and weights $w_\alpha=|\langle\mathcal{S}_\alpha^{(M)}|\mathbf{v},M\rangle|^2$, time-dependent perturbation theory gives the parameter-free Fermi's Golden Rule (FGR) decay rate
\begin{equation}
    \Gamma_{\mathrm{FGR}}(\delta t) = 2\pi (\delta t)^2 \sum_\alpha w_\alpha \bra{\mathcal{S}_\alpha^{(M)}}\tilde{V}\,\delta(E_\alpha - H_0)\,\tilde{V}\ket{\mathcal{S}_\alpha^{(M)}}.
    \label{eq:sm_fgr}
\end{equation}
Evaluating the weighted density of states $\bar{\rho}_{\mathrm{FGR}}(E)=\sum_\alpha w_\alpha\bra{\mathcal{S}_\alpha^{(M)}}\tilde{V}\delta(E-H_0)\tilde{V}\ket{\mathcal{S}_\alpha^{(M)}}$ in the untruncated $K=0$ sector via the kernel polynomial method~\cite{Weisse2006RMP} reproduces the Lanczos--Krylov decay rates $\Gamma_{\mathcal{S}}\propto(\delta t)^2$ across $\delta t/t_0\in[0.025,0.22]$ for $N=10$ ($U/t_0=0,1.4,2.0$) and $N=12$ ($U/t_0=1.4$) with no free parameters [Fig.~\ref{fig:sm_mott_fgr}(a)].

To establish the system-size scaling of the leakage rate, decompose $\tilde{V} = \sum_{b\in E} \tilde{v}_b$ over the $N_b = |E| = \bar{z}N/2$ undirected bonds, where $\bar{z} = 2N_b/N$ is the average coordination number ($\bar{z}=z$ for PBC). Because $\tilde{v}_b|\Psi_n\rangle$ creates a single doublon--holon pair localized exclusively on bond $b$ via constructive interference of the $c$- and $v$-hopping paths, states generated by distinct bonds are mutually orthogonal. Counting the $\binom{N-2}{n-1}$ active configurations per oriented pair yields the exact matrix element
\begin{equation}
\langle \Psi_n | \tilde{V}^2 | \Psi_n \rangle
= 2 N_b \frac{\binom{N-2}{n-1}}{\binom{N}{n}}
= \bar{z}\,\frac{n(N-n)}{N-1},
\end{equation}
which fixes the integrated spectral weight (zeroth moment) of $\bar{\rho}_{\mathrm{FGR}}(E)$ as $\int dE\,\bar{\rho}_{\mathrm{FGR}}(E) = \bar{z}\sum_{n=0}^{d_M-1} p_n \frac{n(N-n)}{N-1}$, where $p_n = \sum_\alpha w_\alpha |c_{\alpha,n}|^2$ (using that $\tilde{V}$ conserves $n$ and commutes with $a,a^\dagger$). By contrast, because $[H_f, \tilde{v}_b]$ acts locally around bond $b$ on the zero-doublon state $|\Psi_n\rangle$ and the cavity coupling shifts energy at scale $g\sqrt{m}$, the energy variance of the normalized single-doublon spectrum $\hat{\rho}_{\mathrm{FGR}}(E) = \bar{\rho}_{\mathrm{FGR}}(E)/\!\int dE'\,\bar{\rho}_{\mathrm{FGR}}(E')$ remains $\mathcal{O}(1)$ with width governed by the intensive single-doublon bandwidth $2W_b \sim 2\bar{z}t_0$. Consequently, the global FGR decay rate obeys
\begin{equation}
\begin{split}
\Gamma_{\mathrm{FGR}} &\propto \bar{z}(\delta t)^2 \sum_{n=0}^{d_M-1} p_n \frac{n(N-n)}{N-1} \\
&\sim \begin{cases}
\mathcal{O}\bigl(\bar{z}N(\delta t)^2\bigr), & \text{fixed } m = M/N, \\
\mathcal{O}\bigl(\bar{z}M(\delta t)^2\bigr), & \text{fixed } M \ll N.
\end{cases}
\end{split}
\end{equation}
At fixed excitation density $m$, the global survival decays as $\langle P_{\mathcal{S}}\rangle(t) \sim e^{-\Gamma_{\mathrm{glob}} t}$ with an extensive rate $\Gamma_{\mathrm{glob}} = N\gamma_{\mathrm{loc}} \propto N$, whereas the per-site leakage rate $\gamma_{\mathrm{loc}} = \Gamma_{\mathrm{glob}}/N$ remains intensive, in agreement with the flattening of $\Gamma/N$ in Fig.~\ref{fig:sm_mott_fgr}(c).

\subsection{Second-Order Schrieffer--Wolff Effective Hamiltonian}

When $U$ exceeds $U_c$, the single-doublon continuum $\bar{\rho}_{\mathrm{FGR}}(E)$ shifts above the scar energy window $\mathcal{S}$ [Fig.~\ref{fig:sm_mott_fgr}(b), inset], closing the resonant single-doublon decay channel. In this large-$U$ regime, we apply a Schrieffer--Wolff (SW) unitary transformation~\cite{Schrieffer1966PR,MacDonald1988PRB,Bravyi2011AnnPhys},
\begin{align}
    H_{\mathrm{eff}} &= e^{S} H e^{-S} \nonumber\\
    &= H_0 + \big([S,H_0]+V_{\mathrm{pert}}\big) + \frac{1}{2}[S,V_{\mathrm{pert}}] + \mathcal{O}\!\left(\frac{\delta t^3}{U^2}\right),
    \label{eq:sm_sw_exp}
\end{align}
where the anti-Hermitian generator $S$ removes first-order coupling between the zero-doublon sector $\mathcal{H}_f^{(0)}$ ($D_{\mathbf{r}}=0$) and the single-doublon sector $\mathcal{H}_f^{(1)}$ via $[S,H_0]=-V_{\mathrm{pert}}$. Since creating a nearest-neighbor doublon--holon pair costs interaction energy $\Delta E_{\mathrm{DH}}=U-V$ (up to $\mathcal{O}(t_0)$ kinetic broadening), $S\simeq \frac{1}{U-V}(P_1 V_{\mathrm{pert}} P_0 - P_0 V_{\mathrm{pert}} P_1) = \mathcal{O}(\delta t/(U-V))$, where $P_0$ and $P_1$ project onto $\mathcal{H}_f^{(0)}$ and $\mathcal{H}_f^{(1)}$, respectively.
\begin{figure*}[t]
    \centering
    \includegraphics[width=0.98\textwidth]{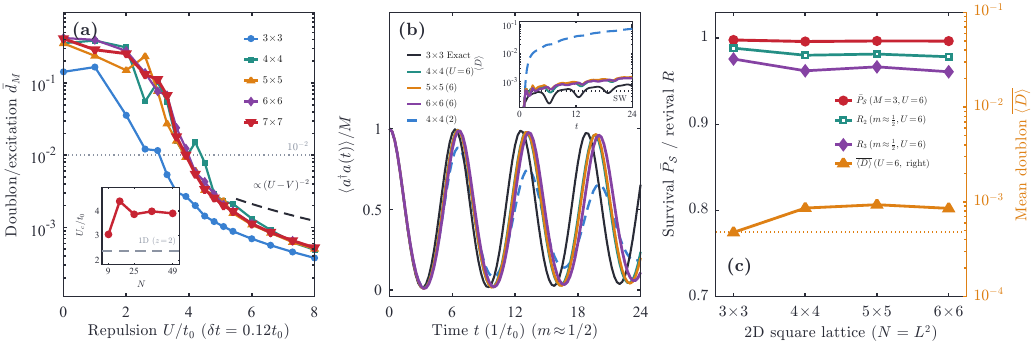}
    \caption{Unified pure-2D finite-size scaling on square lattices at $\delta t=0.12\,t_0$ and $T=24/t_0$. (a) Exact untruncated PBC Krylov ($M=3$, full $D_4$ symmetry, $3\times 3$ to $7\times 7$, $N=9\text{--}49$) doublon number per excitation $\bar{d}_M(U)$ vs.\ $U/t_0$ showing collapse onto the 2D second-order SW tail $\propto (U-V)^{-2}$ (dashed) and the threshold $\bar{d}_M=10^{-2}$ (dotted); inset shows the uniformly extracted threshold $U_c(N)/t_0$ converging near $3.9\text{--}4.0\,t_0$ compared with the 1D ($z=2$) benchmark $U_c^{\mathrm{1D}}\approx 2.4\,t_0$. (b) Finite-density ($m\approx 1/2$) 2D OBC photon revivals $\langle a^\dagger a(t)\rangle/M$ at $U=6\,t_0$ combining exact $3\times 3$ Krylov with matched high-$\chi$ GSE-TDVP ($\chi=187\text{--}189$ on $4\times 4$--$6\times 6$, solid), contrasted with the converged $4\times 4$ melted bulk reference ($U=2\,t_0$, $\chi=207$, dashed); inset shows log-scale local doublon density $\langle D(t)\rangle$ against the bandwidth-dressed Eq.~\eqref{eq:sm_D_SW} SW level (dotted) and the melted reference. (c) Dual-axis $U=6\,t_0$ 2D scaling summary from $3\times 3$ to $6\times 6$: exact $M=3$ survival $\bar{P}_{\mathcal{S}}$ and finite-density revival peaks $R_2, R_3$ (left axis), alongside the mean doublon density $\overline{\langle D\rangle}$ against the Eq.~\eqref{eq:sm_D_SW} SW reference (right axis).}
    \label{fig:sm_2d_scaling}
\end{figure*}

This transformation gives two quantitative results that match our numerical data. First, transforming the doublon density back to the physical frame gives $e^{-S}D e^{S} = D + [D,S] + \frac{1}{2}[[D,S],S] + \cdots$; on any zero-doublon state $\ket{\Psi_n}$ ($D\ket{\Psi_n}=0$), the leading expectation value comes from virtual single-doublon mixing,
\begin{equation}
    \langle D\rangle_{\mathrm{SW}} = \frac{1}{N}\bra{\Psi_n} S^\dagger \hat{N}_D S \ket{\Psi_n} \simeq \frac{z(\delta t)^2}{(U-V)^2}\,\frac{n(N-n)}{N(N-1)},
    \label{eq:sm_D_SW}
\end{equation}
where $z$ is the coordination number (replaced by $\bar{z}=2N_b/N$ under OBC). Including the finite single-doublon kinetic half-bandwidth $W_b\simeq zt_0$ replaces $(U-V)^{-2}$ by the band-averaged denominator $\Delta/(\Delta^2-W_b^2)^{3/2}$ ($\Delta=U-V$), yielding $\overline{\langle D\rangle}_{\mathrm{SW}}\sim 10^{-3}$ in 1D ($U=4\,t_0, \delta t=0.16\,t_0$) and $\sim 5\times 10^{-4}$ in 2D ($U=6\,t_0, \delta t=0.12\,t_0$), in quantitative agreement with the plateaus in Fig.~\ref{fig:sm_mott_fgr}(d) and Fig.~\ref{fig:sm_2d_scaling}(b)--(c). Second, projecting the second-order effective Hamiltonian $H_{\mathrm{eff}}^{(2)}=\frac{1}{2}P_0[S,V_{\mathrm{pert}}]P_0 \simeq -\frac{1}{U-V}P_0 V_{\mathrm{pert}} P_1 V_{\mathrm{pert}} P_0$ onto the zero-doublon subspace yields nearest-neighbor exciton superexchange of scale $J_{\mathrm{ex}}\sim(\delta t)^2/(U-V)$:
\begin{equation}
    H_{\mathrm{eff}}^{(2)} \simeq -\frac{(\delta t)^2}{2(U-V)}\sum_{\langle\mathbf{r},\mathbf{r}'\rangle}\left(\frac{1}{2}+2\mathbf{s}_{\mathbf{r}}^{\perp}\cdot\mathbf{s}_{\mathbf{r}'}^{\perp} - 2s_{\mathbf{r}}^z s_{\mathbf{r}'}^z\right),
    \label{eq:sm_heff2}
\end{equation}
with local pseudospin operators $s_{\mathbf{r}}^+=\xi_{\mathbf{r}}c_{\mathbf{r}}^\dagger v_{\mathbf{r}}$ and $s_{\mathbf{r}}^z=\frac{1}{2}(n_{\mathbf{r},c}-n_{\mathbf{r},v})$. Its diagonal expectation value on $\ket{\Psi_n}\in\mathcal{S}_0$ produces a weak Kerr-like energy shift inside the scar ladder,
\begin{equation}
    \Delta E_n^{(2)} \approx -\frac{z(\delta t)^2}{(U-V)(N-1)}\,n(N-n),
    \label{eq:sm_kerr}
\end{equation}
while the off-diagonal terms of $H_{\mathrm{eff}}^{(2)}$ (coming from bond-dependent shifts in $H_{\mathrm{DH}}$ and the finite bandwidth of $\mathcal{H}_f^{(1)}$) couple $\mathcal{S}_0$ at order $\mathcal{O}((\delta t)^2/(U-V))$ to non-scar $D_{\mathbf{r}}=0$ spin-wave states. This second-order process explains the slow residual decay of $\langle P_{\mathcal{S}}\rangle(t)$ at large $U$ even after $\langle D(t)\rangle$ reaches its $\sim 10^{-3}$ virtual plateau [Fig.~\ref{fig:sm_mott_fgr}(d)]. 

Meanwhile, energy-conserving real doublon creation requires multi-particle processes of order $U/t_0$, leading to the exponential prethermal lifetime scaling $\tau_{\mathcal{S}}\propto e^{c U/t_0}$ ($c\approx 1.97$) across $N=8,10,12$ in Fig.~\ref{fig:sm_mott_fgr}(b)~\cite{Strohmaier2010PRL,Sensarma2010PRB,Abanin2017CMP,Mori2018JPB,Lin2020PRR}. In this large-$U$ regime at fixed finite density $m$, $\langle D\rangle_{\mathrm{SW}}$ remains $\mathcal{O}(1)$, whereas both the perturbative bare-overlap deficit $1-\langle P_{\mathcal{S}}\rangle_{\mathrm{SW}}\simeq N\langle D\rangle_{\mathrm{SW}}$ (for $N\langle D\rangle_{\mathrm{SW}}\ll 1$) and the residual global decay rate $\Gamma_{\mathrm{glob}}$ from the $N_b=\mathcal{O}(N)$ bond terms of $H_{\mathrm{eff}}^{(2)}$ scale extensively as $\mathcal{O}(N)$ [leaving $\Gamma_{\mathrm{glob}}/N$ intensive, Fig.~\ref{fig:sm_mott_fgr}(c)]. Thermodynamic-limit stability is therefore diagnosed by $N$-independent lifetimes of local and intensive observables rather than of the global overlap $\langle P_{\mathcal{S}}\rangle(t)$~\cite{Lin2020PRR}.

\subsection{Two-Dimensional Finite-Size Scaling}

The scaling analysis above dictates how prethermal stability should be diagnosed as $N$ grows. Because both the single-doublon bandwidth ($2W_b \sim 2zt_0$, i.e., $\sim 8t_0$ in 2D vs.\ $\sim 4t_0$ in 1D) and the collective light--matter splitting ($\sim g\sqrt{m}$) are intensive $\mathcal{O}(1)$ scales, the crossover threshold $U_c$ is set by an intensive band-edge criterion rather than growing with $N$. Meanwhile, the two filling limits separate global and intensive scaling: at fixed $M \ll N$, both the leakage rate and the total virtual doublon number $\langle \hat{N}_D \rangle_{\mathrm{SW}} = N\langle D \rangle_{\mathrm{SW}}$ scale as $\mathcal{O}(\bar{z}M)$, so the global survival $\bar{P}_{\mathcal{S}}$ and the time-averaged doublon number per excitation $\bar{d}_M(U) = \frac{1}{MT}\int_0^T dt\,\langle \hat{N}_D(t)\rangle$ remain $\mathcal{O}(1)$; at fixed finite density $m = M/N$, the global survival rate and bare-overlap deficit scale extensively as $\mathcal{O}(\bar{z}N)$, so thermodynamic-limit stability is instead captured by intensive observables such as $\langle a^\dagger a(t)\rangle/M$ and $\langle D(t)\rangle$. Figure~\ref{fig:sm_2d_scaling} tests both regimes on 2D square lattices ($L \times L$, $N=L^2$) under the unified parameters $\delta t = 0.12\,t_0$ and $T = 24/t_0$, matching Figs.~\ref{fig:open_system} and~\ref{fig:sm_driven}.

We first examine the dilute limit ($M=3$) on periodic square tori from $3\times 3$ to $7\times 7$ ($N=9\text{--}49$) using symmetry-reduced, untruncated Krylov evolution [Fig.~\ref{fig:sm_2d_scaling}(a)]. For $U \gtrsim 4\,t_0$, $\bar{d}_M(U)$ collapses across lattice sizes onto a single curve following the second-order Schrieffer--Wolff tail $\propto (U-V)^{-2}$, consistent with $\langle \hat{N}_D \rangle_{\mathrm{SW}} \sim \mathcal{O}(zM)$ in Eq.~\eqref{eq:sm_D_SW} and the resulting $N$-independence of $\bar{d}_M$. Defining the crossover uniformly via $\bar{d}_M(U_c) = 10^{-2}$ yields bounded convergence to $U_c^{\mathrm{2D}} \approx 3.9\text{--}4.0\,t_0$ for $L \ge 5$ [Fig.~\ref{fig:sm_2d_scaling}(a), inset], with a lower value on $3\times 3$ and mild even--odd oscillations reflecting whether $\mathbf{k}=(\pi,\pi)$ lies on the discrete Brillouin-zone grid. Relative to $U_c^{\mathrm{1D}} \approx 2.4\,t_0$ [Fig.~\ref{fig:sm_mott_fgr}(b)], the larger threshold reflects the doubled coordination number ($z=2\to 4$) and correspondingly broader single-doublon continuum.

To probe stability at finite excitation density ($M = \lfloor N/2 \rfloor$, $m \approx 1/2$), we combine exact Krylov evolution on $3\times 3$ with $(N,M)$-conserving GSE-TDVP dynamics on $4\times 4$--$6\times 6$ under 2D OBC [Fig.~\ref{fig:sm_2d_scaling}(b)]. Deep in the Mott-gapped regime ($U = 6\,t_0 > U_c^{\mathrm{2D}}$), the normalized photon density $\langle a^\dagger a(t)\rangle/M$ exhibits persistent, nearly identical nonlinear revivals across all four sizes, whereas the $U = 2\,t_0$ reference ($4\times 4$, below $U_c^{\mathrm{2D}}$) is rapidly damped by doublon production. Correspondingly, $\langle D(t)\rangle$ at $U = 6\,t_0$ collapses across $4\times 4$--$6\times 6$ onto a low virtual plateau around $\overline{\langle D\rangle} \approx 9\times 10^{-4}$ [Fig.~\ref{fig:sm_2d_scaling}(b), inset], tracking the bandwidth-dressed Eq.~\eqref{eq:sm_D_SW} scale and remaining nearly two orders of magnitude below the melted reference. Figure~\ref{fig:sm_2d_scaling}(c) summarizes these $U = 6\,t_0$ diagnostics alongside the fixed-$M$ survival $\bar{P}_{\mathcal{S}}$: as expected above, the dilute-limit global survival stays near $0.997$, while the finite-density intensive observables---the second and third revival peaks $R_{2,3}$ of $\langle a^\dagger a(t)\rangle/M$ ($R_2 \approx 0.98$, $R_3 \approx 0.96\text{--}0.98$) and $\overline{\langle D\rangle}$---all remain essentially flat toward large $N$. The mild remaining variations follow from finite-size geometry: under 2D OBC, the reduced average coordination number $\bar{z}(L) = 4(L-1)/L$ on $3\times 3$ lowers both the active bond factor and the effective bandwidth $W_b \sim \bar{z}t_0$, placing $3\times 3$ deeper inside the Mott gap and producing the modest step in $\overline{\langle D\rangle}$ before it plateaus across $4\times 4$--$6\times 6$; meanwhile, integer rounding of $M = \lfloor N/2 \rfloor$ leaves $m$ slightly below $1/2$ on odd lattices ($3\times 3, 5\times 5$), accounting for the slight period shift in Fig.~\ref{fig:sm_2d_scaling}(b) and the minor even--odd variation in $R_3$.

\subsection{Next-Nearest-Neighbor Hopping and Parameter Sensitivity}

\begin{figure*}[t]
    \centering
    \includegraphics[width=0.84\textwidth]{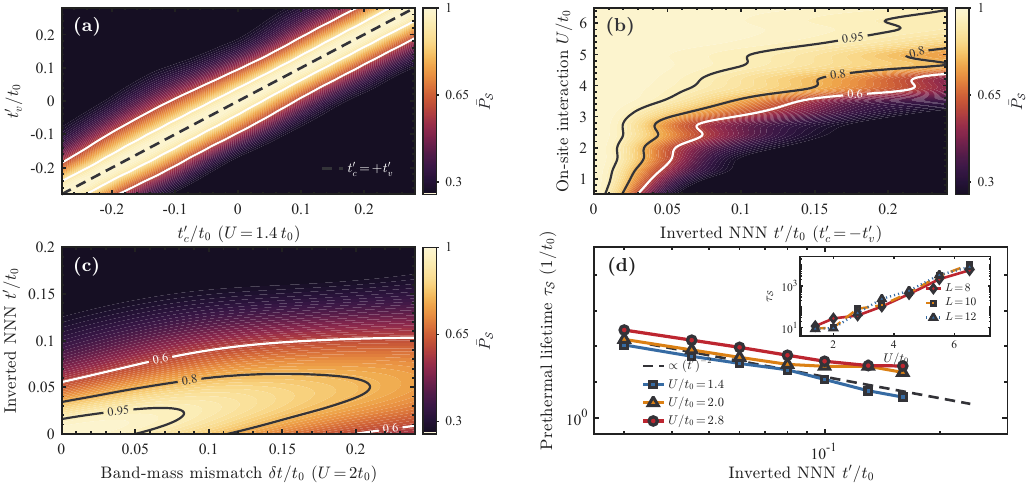}
    \caption{Next-nearest-neighbor hopping ($t'_c, t'_v$) and combined perturbation stability on 1D rings ($N=8, M=4$, scaling to $N=12$). (a) $\bar{P}_{\mathcal{S}}(t'_c/t_0, t'_v/t_0)$ at $U=1.4\,t_0$ showing the exact protected diagonal line $t'_c=+t'_v$. (b) Mott prethermal regime for inverted $t'_c=-t'_v=t'$. (c) Combined stability map $\bar{P}_{\mathcal{S}}(\delta t/t_0, t'/t_0)$ at $U=2.0\,t_0$. (d) Quadratic FGR scaling $\tau_{\mathcal{S}}\propto (t')^{-2}$ and exponential Mott lifetime increase across $N=8$--$12$ (inset).}
    \label{fig:sm_nnn}
\end{figure*}

\begin{figure*}[t]
    \centering
    \includegraphics[width=0.98\textwidth]{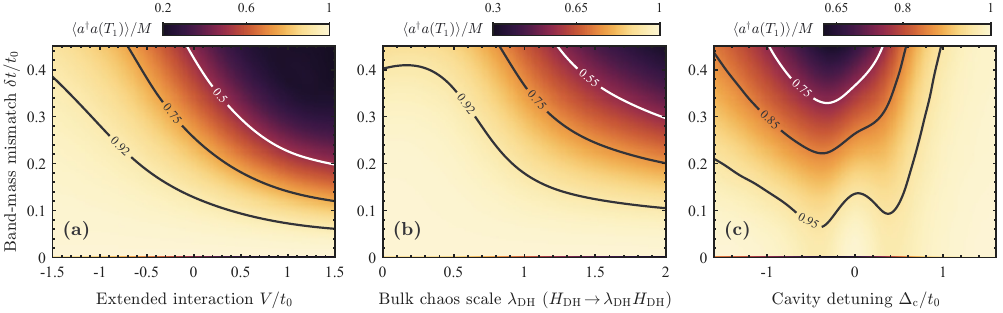}
    \caption{Closed-system parameter-response maps of the first revival peak $\langle a^\dagger a(T_1)\rangle/M$ vs.\ band-mass mismatch $\delta t/t_0$ in the exact $K=0$ sector (1D ring, $N=8, M=4, U=2\,t_0$). (a) Extended interaction $V/t_0$, showing enhanced protection for $V<0$ due to the widened doublon--holon gap $\Delta E_{\mathrm{DH}}=U-V$. (b) Bulk chaos scaling $H_{\mathrm{DH}}\to\lambda_{\mathrm{DH}}H_{\mathrm{DH}}$, demonstrating exact immunity along $\delta t=0$ and bandwidth-driven leakage at large $\lambda_{\mathrm{DH}}$ and $\delta t$. (c) Cavity detuning $\Delta_{\mathrm{c}}/t_0$, confirming detuning-independent decoupling at $\delta t=0$ and suppressed leakage off resonance at finite $\delta t$.}
    \label{fig:sm_param}
\end{figure*}

To map multi-parameter perturbation diagrams densely without doublon truncation, Figs.~\ref{fig:sm_nnn} and~\ref{fig:sm_param} evaluate the exact $K=0$ sector on 1D rings ($N=8$--$12$, $M=N/2$). Next-nearest-neighbor (NNN) hoppings $t'_c, t'_v$ obey the same bond-matching condition Eq.~\eqref{eq:sm_bond_match}. Because NNN bonds connect sites on the same sublattice ($\xi_{\mathbf{r}'}=+\xi_{\mathbf{r}}$ in both the uniform and staggered branches), equal NNN hopping ($t'_c=+t'_v$) commutes with $\eta^+$ and gives an exact high-survival diagonal line in Fig.~\ref{fig:sm_nnn}(a). Mismatched NNN hopping ($t'_c=-t'_v=t'$) shows the same quadratic FGR scaling $\tau_{\mathcal{S}}\propto(t')^{-2}$ and exponential Mott lifetime growth across $N=8$--$12$ [Fig.~\ref{fig:sm_nnn}(b)--(d)].

While exact scar decoupling at $\delta t=0$ holds identically for arbitrary extended interaction $V$, bulk chaos couplings $H_{\mathrm{DH}}$, and cavity detuning $\Delta_{\mathrm{c}}$, these parameters shape the single-doublon continuum $\mathcal{H}_f^{(1)}$ and therefore govern scar resilience once $\delta t\neq 0$. Figure~\ref{fig:sm_param} maps the first photon-revival peak $\langle a^\dagger a(T_1)\rangle/M$ on the $N=8$ ring ($M=4, U=2\,t_0$) across each parameter versus $\delta t/t_0$. In Fig.~\ref{fig:sm_param}(a), attractive nearest-neighbor interaction ($V<0$) widens the doublon--holon excitation gap $\Delta E_{\mathrm{DH}}=U-V$, pushing the high-revival plateau to substantially larger $\delta t$, whereas repulsive $V>0$ shrinks $\Delta E_{\mathrm{DH}}$ and accelerates resonant leakage. In Fig.~\ref{fig:sm_param}(b), rescaling $H_{\mathrm{DH}}\to\lambda_{\mathrm{DH}}H_{\mathrm{DH}}$ leaves the $\delta t=0$ line strictly invariant at unit revival, while larger $\lambda_{\mathrm{DH}}$ at finite $\delta t$ broadens $\mathcal{H}_f^{(1)}$ and lowers its band edge toward $\mathcal{S}$. Figure~\ref{fig:sm_param}(c) likewise confirms detuning-independent decoupling along $\delta t=0$, whereas finite $|\Delta_{\mathrm{c}}|$ shifts the polariton energies away from the peak single-doublon density of states and restores high-visibility revivals. Because both the bond-matching rule Eq.~\eqref{eq:sm_bond_match} and the single-doublon band-edge criterion depend only on local coordination, the same NNN protection diagonal and $(V,\lambda_{\mathrm{DH}},\Delta_{\mathrm{c}})$ response trends extend directly to 2D lattices, with the Mott threshold shifted by the doubled coordination number ($z=2\to 4$).

\section{Driven-Dissipative Theory and Benchmarks}
\label{sm:driven}

\subsection{Open Maxwell--Bloch Analysis and Detuned Contours}

At exact band matching ($\delta t=0$), the Hamiltonian decoupling $(1-P_{\mathcal{S}})HP_{\mathcal{S}}=0$ together with $[a,P_{\mathcal{S}_0}]=[a^\dagger,P_{\mathcal{S}_0}]=0$ ensures that both the coherent and dissipative terms in Eq.~\eqref{eq:lindblad} preserve $\mathcal{S}$, giving exact Liouvillian invariance $(1-\mathcal{P}_{\mathcal{S}})\mathcal{L}\mathcal{P}_{\mathcal{S}}=0$. Evaluating the adjoint master equation $\dot{\langle O\rangle}=\Tr[O\mathcal{L}\rho]$ for $a$, $\eta^-$, and $\eta^z$ in the rotating frame of $\Lambda$ ($\Delta_d=\omega_c-\omega_d$, $\omega_c=E_g$) and rescaling to intensive variables $\alpha=\langle a\rangle/\sqrt{N}$, $s^-=\langle\eta^-\rangle/N$, and $s^z=\langle\eta^z\rangle/N$ leads to the open Maxwell--Bloch equations of cooperative resonance fluorescence~\cite{Drummond1978OptComm,Puri1979PLA,Carmichael1980JPB,Iemini2018PRL}:
\begin{align}
    \dot{\alpha} &= -i\Delta_d\alpha - ig s^- - iF - \frac{\kappa}{2}\alpha, \label{eq:sm_omb_a}\\
    \dot{s}^- &= -i\Delta_d s^- + 2ig\alpha s^z, \label{eq:sm_omb_sm}\\
    \dot{s}^z &= ig(\alpha^* s^- - \alpha s^+), \label{eq:sm_omb_sz}
\end{align}
which conserve the Bloch length $|s^-|^2+(s^z)^2=1/4$ because dissipation acts only on the cavity mode.

On resonance ($\Delta_d=0$), setting the time derivatives to zero in Eq.~\eqref{eq:sm_omb_sm} requires $\alpha_{\mathrm{ss}}s_{\mathrm{ss}}^z=0$, which gives two steady-state branches separated by the threshold drive $F_c=g/2$. Below threshold ($F<F_c$), the physical fixed point has $\alpha_{\mathrm{ss}}=0$, which satisfies Eqs.~\eqref{eq:sm_omb_sm}--\eqref{eq:sm_omb_sz} identically while Eq.~\eqref{eq:sm_omb_a} balances the drive against the collective exciton dipole:
\begin{equation}
    \alpha_{\mathrm{ss}}=0,\quad s_{\mathrm{ss}}^-=-\frac{F}{g},\quad s_{\mathrm{ss}}^z=-\sqrt{\frac{1}{4}-\left(\frac{F}{g}\right)^2}.
    \label{eq:sm_dark_fp}
\end{equation}
In the thermodynamic limit, Eq.~\eqref{eq:sm_dark_fp} is a unique pure collective coherent spin state in $\mathcal{S}_0$ with vanishing electronic entropy $S(\rho_e)\to 0$. It sits on the $n_p=\langle a^\dagger a\rangle\approx 0$ boundary while holding a finite exciton density $n_e/N=\frac{1}{2}-\sqrt{\frac{1}{4}-(F/g)^2}$. Above threshold ($F>F_c$), Eq.~\eqref{eq:sm_dark_fp} no longer exists because $|s^-|\le 1/2$, forcing the bright solution $s_{\mathrm{ss}}^z=0$ ($|s_{\mathrm{ss}}^-|=1/2$). Equation~\eqref{eq:sm_omb_sz} then gives $\operatorname{Im}(\alpha_{\mathrm{ss}}^* s_{\mathrm{ss}}^-)=0$, so $\alpha_{\mathrm{ss}}$ and $s_{\mathrm{ss}}^-$ are collinear. Writing $\alpha_{\mathrm{ss}}=|\alpha_{\mathrm{ss}}|e^{i\phi}$ and $s_{\mathrm{ss}}^-=-\frac{1}{2}e^{i\phi}$ turns Eq.~\eqref{eq:sm_omb_a} into $Fe^{-i\phi}=\frac{g}{2}+i\frac{\kappa}{2}|\alpha_{\mathrm{ss}}|$, whose squared modulus gives the bright steady-state photon number
\begin{equation}
    \frac{\langle a^\dagger a\rangle_{\mathrm{ss}}}{N} = |\alpha_{\mathrm{ss}}|^2 = \frac{4(F^2 - F_c^2)}{\kappa^2}.
    \label{eq:sm_bright_fp}
\end{equation}
Quantum fluctuations along the $s_{\mathrm{ss}}^z=0$ equator mix the bright reduced electronic state $\rho_e=\Tr_{\mathrm{ph}}\rho_{\mathrm{ss}}$ across the $(N+1)$-dimensional scar subspace $\mathcal{S}_0$, raising its entropy to $S(\rho_e)\sim\ln(N+1)$ (still logarithmic and well below the $\mathcal{O}(N)$ bulk entropy), while the steady-state joint distribution $f(n_e,n_p)=\sum_{s\in(n_e,n_p)}\bra{s}\rho_{\mathrm{ss}}\ket{s}$ (plotted as $f/f_{\max}$ in Fig.~\ref{fig:open_system}(b)) moves across the $n_e=N$ boundary into the photon-excess region ($n_e<n_p$).

For nonzero detuning ($\Delta_d\neq 0$), solving Eq.~\eqref{eq:sm_omb_sm} for $s^-=(2g\alpha/\Delta_d)s^z$ and using $|s^-|^2+(s^z)^2=1/4$ gives the lower-branch inversion $s^z=-\frac{1}{2}|\Delta_d|/\sqrt{\Delta_d^2+4g^2 n_{\mathrm{sc}}}$ (with $n_{\mathrm{sc}}\equiv|\alpha_{\mathrm{ss}}|^2$) and dipole $s^-=-g\alpha\,\operatorname{sgn}(\Delta_d)/\sqrt{\Delta_d^2+4g^2 n_{\mathrm{sc}}}$. Substituting into Eq.~\eqref{eq:sm_omb_a} yields $[-i\Delta_d + ig^2\operatorname{sgn}(\Delta_d)/\sqrt{\Delta_d^2+4g^2 n_{\mathrm{sc}}} - \kappa/2]\alpha_{\mathrm{ss}}=iF$, whose modulus squared gives the semiclassical steady-state contour equation plotted as dashed curves in Fig.~\ref{fig:open_system}(a):
\begin{equation}
    n_{\mathrm{sc}}\!\left[\left(\frac{\kappa}{2g}\right)^2 \!+\! \left(\frac{|\Delta_d|}{g} \!-\! \frac{1}{\sqrt{(\Delta_d/g)^2 \!+\! 4n_{\mathrm{sc}}}}\right)^2\right] = \left(\frac{F}{g}\right)^2.
    \label{eq:sm_detuned_contour}
\end{equation}
At resonance ($\Delta_d=0$), we quantify multipartite electronic entanglement from the eigendecomposition $\rho_e=\sum_j p_j\ket{j}\bra{j}$ using the mixed-state quantum Fisher information~\cite{Braunstein1994PRL,Pezze2018RMP}
\begin{equation}
    F_Q[\rho_e,\eta^z] = 2\sum_{j,k}\frac{(p_j - p_k)^2}{p_j + p_k}\,|\bra{j}\eta^z\ket{k}|^2,
    \label{eq:sm_mixed_qfi}
\end{equation}
whose peak exceeds the standard quantum limit ($F_Q[\rho_e,\eta^z]/N>1$) just below $F_c$ as $N$ grows from $8$ to $64$ [Fig.~\ref{fig:open_system}(a), inset].

\subsection{Mechanism of the Pump-Off Superradiant Flash}

Turning off the drive ($F\to 0$ at $t=t_{\mathrm{off}}$) provides a direct optical way to separate pure dark-scar coherence from mixed bright-scar or melted-bulk states. From Eq.~\eqref{eq:sm_omb_a}, the photon-number rate equation is $\frac{d}{dt}|\alpha|^2 = -\kappa|\alpha|^2 + 2g\operatorname{Im}(\alpha^* s^-) + 2F\operatorname{Im}\alpha$. In the dark steady state ($F<F_c$, $U=6\,t_0$), destructive interference maintains a finite collective dipole $s_{\mathrm{ss}}^-=-F/g$ while keeping the cavity nearly empty ($\alpha_{\mathrm{ss}}\approx 0$). Setting $F\to 0$ at $t=t_{\mathrm{off}}$ immediately breaks this balance and gives a nonzero cavity-field derivative:
\begin{align}
    \dot{\alpha}(t_{\mathrm{off}}^+) &= -ig s_{\mathrm{ss}}^- = +iF \neq 0, \nonumber\\
    \frac{\langle a^\dagger a(t)\rangle}{N} &\simeq F^2(t-t_{\mathrm{off}})^2.
    \label{eq:sm_flash}
\end{align}
The stored excitons therefore radiate coherently into the cavity as an upward flash, followed by underdamped vacuum-Rabi oscillations in the strong-coupling regime $\kappa=0.35g<2g$ [Fig.~\ref{fig:open_system}(c)]. In the bright steady state ($F>F_c$, $U=6\,t_0$), by contrast, Eq.~\eqref{eq:sm_omb_sz} gives $\operatorname{Im}(\alpha_{\mathrm{ss}}^* s_{\mathrm{ss}}^-)=0$ before switch-off, so setting $F\to 0$ leaves the light--matter energy transfer zero at $t_{\mathrm{off}}^+$ and forces a negative initial slope:
\begin{equation}
    \left.\frac{d}{dt}\frac{\langle a^\dagger a\rangle}{N}\right|_{t_{\mathrm{off}}^+} = -\kappa\frac{\langle a^\dagger a\rangle_{\mathrm{ss}}}{N} < 0.
    \label{eq:sm_bright_decay}
\end{equation}
The high-entropy bright steady state therefore decays monotonically without oscillation. In the small-$U$ melted bulk ($U=2\,t_0, F=0.36g$), doublon creation destroys the collective dark-state interference, raising the pre-switch-off photon number and likewise producing monotonic decay without a flash.

\subsection{Charge-Current Decomposition under Band-Mass Mismatch}

Writing $t_c=t_0+\delta t/2$ and $t_v=t_0-\delta t/2$ in the uniform branch (or $t_v=-t_0+\delta t/2$ in the staggered branch), the $x$-direction charge current $J_{\mathrm{ch}}=i\sum_{\mathbf{r}}(t_c c_{\mathbf{r}+\hat{\mathbf{x}}}^\dagger c_{\mathbf{r}} + t_v v_{\mathbf{r}+\hat{\mathbf{x}}}^\dagger v_{\mathbf{r}} - \mathrm{H.c.})$ splits into symmetric charge and antisymmetric counterflow parts:
\begin{equation}
    J_{\mathrm{ch}} = t_0 J_{\mathrm{ch}}^{(0)} + \frac{\delta t}{2} J_{\mathrm{cf}}^{(0)},
    \label{eq:sm_Jch_decomp}
\end{equation}
where $J_{\mathrm{ch}}^{(0)}=i\sum_{\mathbf{r}}(c_{\mathbf{r}+\hat{\mathbf{x}}}^\dagger c_{\mathbf{r}}+v_{\mathbf{r}+\hat{\mathbf{x}}}^\dagger v_{\mathbf{r}}-\mathrm{H.c.})$ and $J_{\mathrm{cf}}^{(0)}=i\sum_{\mathbf{r}}(c_{\mathbf{r}+\hat{\mathbf{x}}}^\dagger c_{\mathbf{r}}-v_{\mathbf{r}+\hat{\mathbf{x}}}^\dagger v_{\mathbf{r}}-\mathrm{H.c.})$. Because $J_{\mathrm{ch}}^{(0)}$ obeys the same bond cancellation as Eq.~\eqref{eq:sm_bond_match}, we have $[J_{\mathrm{ch}}^{(0)},\eta^+]=0$ and $J_{\mathrm{ch}}^{(0)}\ket{\mathbf{v}}=0$, so $J_{\mathrm{ch}}^{(0)}P_{\mathcal{S}_0}\equiv 0$. At exact band matching ($\delta t=0$), $J_{\mathrm{ch}}P_{\mathcal{S}}\equiv 0$ eliminates linear charge response on $\mathcal{S}$. At finite mismatch ($\delta t=0.12\,t_0$), any steady state inside $\mathcal{S}_0$ satisfies $J_{\mathrm{ch}}P_{\mathcal{S}_0}=\frac{\delta t}{2}J_{\mathrm{cf}}^{(0)}P_{\mathcal{S}_0}$, which suppresses the integrated spectral weight of $C_{\mathrm{ch}}(\omega)$ by $(\delta t/2t_0)^2=3.6\times 10^{-3}$ relative to the energy-matched thermal bulk $\rho_{\mathrm{th}}$, where $J_{\mathrm{ch}}^{(0)}$ gives $\mathcal{O}(t_0^2)$ metallic weight. Furthermore, because $J_{\mathrm{cf}}^{(0)}\mathcal{S}_0\subset\mathcal{H}_f^{(1)}$ creates single-doublon excitations near energy $U$, the residual dark-scar spectrum peaks near $\omega\approx U$ with strong sub-gap suppression ($\omega<U$), while the bright state has slightly larger broadband weight due to higher exciton occupancy and small $\mathcal{O}(1-\langle P_{\mathcal{S}}\rangle)$ doublon leakage. Evolving $J_{\mathrm{ch}}(t)=e^{iH_f t}J_{\mathrm{ch}}e^{-iH_f t}$ under the fermionic Hamiltonian $H_f$ in Eq.~\eqref{eq:cond_def} separates these intrinsic fermionic current fluctuations of $\rho_e$ from cavity dynamics and provides a direct test of confinement inside $\mathcal{S}_0$.

\subsection{2D Convergence, Loss-Rate, and Finite-Size Benchmarks}

\begin{figure*}[t]
    \centering
    \includegraphics[width=0.84\textwidth]{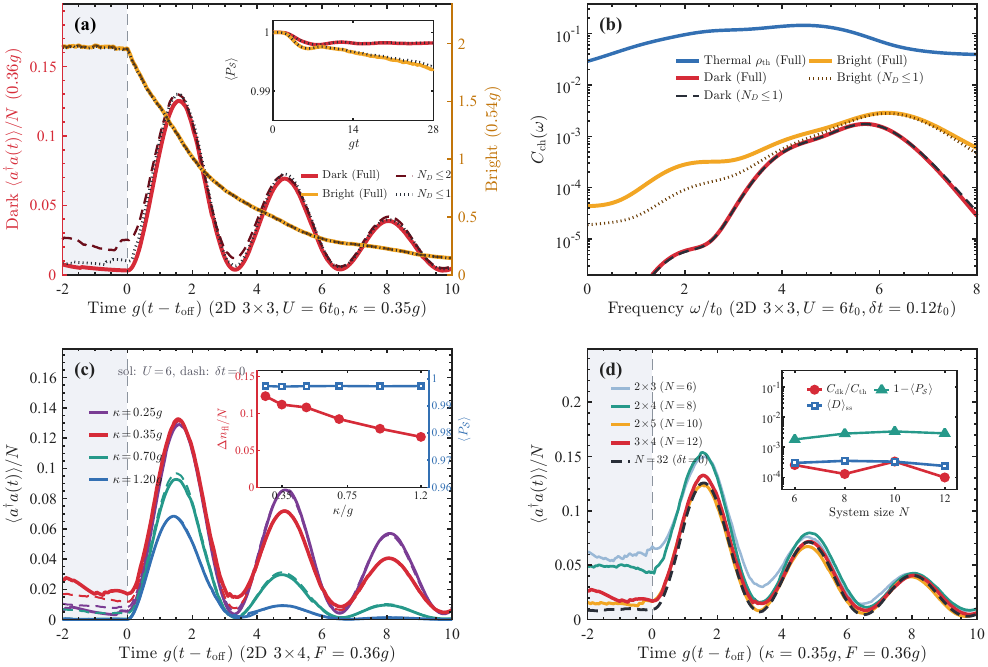}
    \caption{2D driven-dissipative convergence benchmarks at the Main Text parameters ($\kappa=0.35g$, $F_{\mathrm{dark}}=0.36g$, $F_{\mathrm{bright}}=0.54g$, $U=6\,t_0$, $\delta t=0.12\,t_0$). (a) Doublon-truncation check on a 2D $3\times 3$ lattice ($N=9$) comparing $N_D\le 1$, $N_D\le 2$, and the full Hilbert space ($N_D\le 4$) for dual-axis pump-off emission (left: dark $0.36g$; right: bright $0.54g$); inset shows $\langle P_{\mathcal{S}}\rangle(t)$. (b) Charge current-current spectral function $C_{\mathrm{ch}}(\omega)$ on 2D $3\times 3$ across truncation sectors compared with the full-Hilbert thermal ensemble $\rho_{\mathrm{th}}$. (c) Cavity-loss sweep ($\kappa/g=0.25$--$1.20$) on 2D $3\times 4$ ($N=12, N_D\le 1$, solid) compared with ideal $\delta t=0$ (dashed); inset shows flash amplitude $\Delta n_{\mathrm{fl}}/N$ and steady-state $\langle P_{\mathcal{S}}\rangle$. (d) 2D finite-size scaling ($2\times 3, 2\times 4, 2\times 5, 3\times 4$; $N=6,8,10,12$ at $\kappa=0.35g$) against ideal $N=32$; inset shows the integrated sub-gap ratio $C_{\mathrm{dk}}/C_{\mathrm{th}}$, $\langle D\rangle_{\mathrm{ss}}$, and $1-\langle P_{\mathcal{S}}\rangle$.}
    \label{fig:sm_driven}
\end{figure*}

Figure~\ref{fig:sm_driven} presents driven-dissipative convergence and scaling benchmarks on 2D square tori ($z=4$) at the Main Text parameters ($\kappa=0.35g$, $F_{\mathrm{dark}}=0.36g$, $F_{\mathrm{bright}}=0.54g$, $U=6\,t_0$, $\delta t=0.12\,t_0$). On a $3\times 3$ lattice ($N=9$) [Figs.~\ref{fig:sm_driven}(a)--(b)], comparing the single-doublon subspace ($N_D\le 1$) against $N_D\le 2$ and the full Hilbert space ($N_D\le 4$) in the $(\mathbf{K}=(0,0), R_x=+1, R_y=+1)$ sector confirms quantitative convergence: both dark and bright pump-off curves collapse across truncations ($\langle P_{\mathcal{S}}\rangle\approx 0.998$ dark and $0.992$ bright, agreeing within $0.04\%$, with $\langle D\rangle\approx 2.0\times 10^{-4}$). Likewise, $C_{\mathrm{ch}}(\omega)$ [Fig.~\ref{fig:sm_driven}(b)] reproduces the upper-Hubbard feature ($\omega\approx 6\,t_0$), preserves $C_{\mathrm{dark}}(\omega)<C_{\mathrm{bright}}(\omega)\ll C_{\mathrm{th}}(\omega)$, and stays suppressed by more than two orders of magnitude below the full-Hilbert thermal reference $\rho_{\mathrm{th}}$ at low frequency.

Sweeping cavity loss across $\kappa/g\in[0.25,1.20]$ on the 2D $3\times 4$ lattice ($N=12, N_D\le 1, F=0.36g$) confirms that the pump-off flash closely tracks the ideal $\delta t=0$ response across the full range [Fig.~\ref{fig:sm_driven}(c)], with steady-state $\langle P_{\mathcal{S}}\rangle>0.996$ and flash amplitude scaling smoothly from $\Delta n_{\mathrm{fl}}/N=0.124$ ($\kappa=0.25g$) to $0.068$ ($\kappa=1.20g$). Finally, 2D finite-size scaling across $2\times 3$ to $3\times 4$ ($N=6\text{--}12$) at $\kappa=0.35g$ [Fig.~\ref{fig:sm_driven}(d)] shows the pre-switch-off dark photon baseline decreasing monotonically ($0.059\to 0.021$) toward the large-$N$ ideal limit ($0.009$ at $N=32$), while intensive diagnostics stay stable ($\langle D\rangle_{\mathrm{ss}}\approx 2.4\text{--}3.5\times 10^{-4}$, sub-gap ratio $C_{\mathrm{dk}}/C_{\mathrm{th}}\lesssim 3.4\times 10^{-4}$, and $\langle P_{\mathcal{S}}\rangle\ge 0.9966$).

\subsection{1D Ring Companion Benchmarks}

\begin{figure*}[t]
    \centering
    \includegraphics[width=0.84\textwidth]{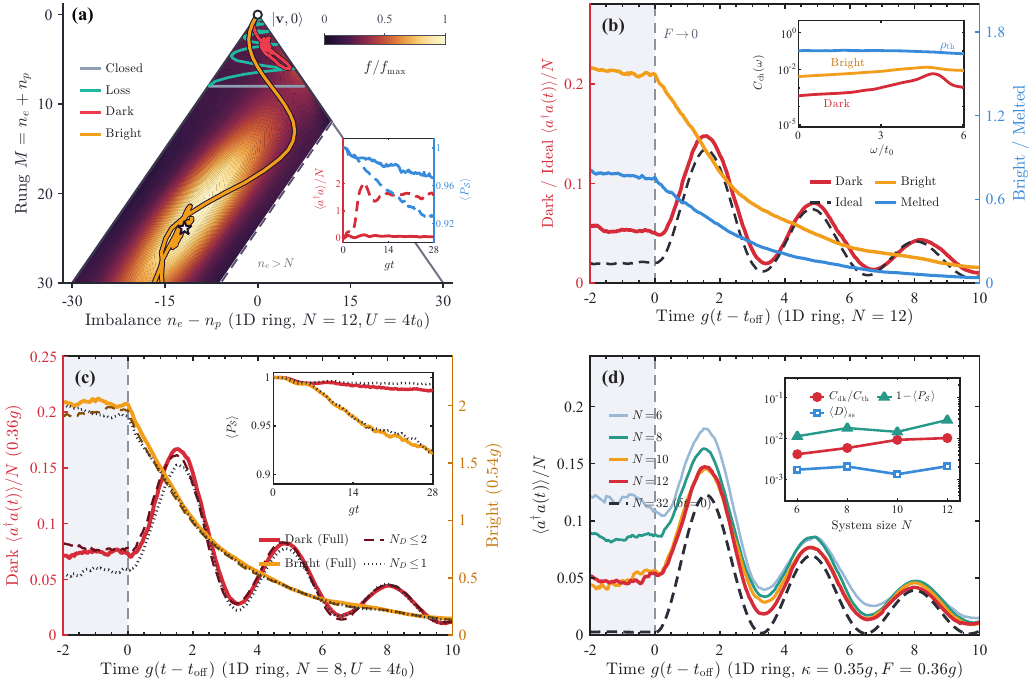}
    \caption{1D ring companion benchmarks ($z=2$, $\kappa=0.35g$, $F_{\mathrm{dark}}=0.36g$, $F_{\mathrm{bright}}=0.54g$, $U=4\,t_0$, $\delta t=0.16\,t_0$). (a) Scar-triangle trajectories on a 1D $N=12$ ring ($N_D\le 1$) over the bright Fock distribution $f/f_{\max}$; inset shows $\langle a^\dagger a(t)\rangle/N$ (red, left axis) and $\langle P_{\mathcal{S}}\rangle(t)$ (blue, right axis) for Dark (solid) and Bright (dashed). (b) Dual-axis pump-off dynamics on 1D $N=12$ for Dark ($U=4\,t_0$) and Ideal ($\delta t=0$) on the left axis ($0.36g$), alongside Bright ($0.54g$) and full-Hilbert Melted ($U=1.4\,t_0, F=0.36g$) on the right axis; inset compares $C_{\mathrm{ch}}(\omega)$ at $U=4\,t_0$ against $\rho_{\mathrm{th}}$. (c) Doublon-truncation check on 1D $N=8$ ($N_D\le 1, \le 2$, and full $N_D\le 4$); inset shows $\langle P_{\mathcal{S}}\rangle(t)$. (d) 1D finite-size scaling ($N=6,8,10,12$) against ideal $N=32$; inset shows $C_{\mathrm{dk}}/C_{\mathrm{th}}$, $\langle D\rangle_{\mathrm{ss}}$, and $1-\langle P_{\mathcal{S}}\rangle$.}
    \label{fig:sm_driven_1d}
\end{figure*}

To confirm that driven-dissipative scar control, the pump-off flash, and charge-current suppression do not depend on dimensionality, Fig.~\ref{fig:sm_driven_1d} shows companion benchmarks on 1D rings ($z=2$). Because the kinetic bandwidth is halved in 1D ($U_c^{\mathrm{1D}}\approx 2.4\,t_0$), strong Mott protection already holds at $U=4\,t_0$ and $\delta t=0.16\,t_0$. On a 1D $N=12$ ring at $\kappa=0.35g$ [Figs.~\ref{fig:sm_driven_1d}(a)--(b)], the scar-triangle trajectories reproduce all four regimes (Closed, Loss, Dark, Bright) with $\langle P_{\mathcal{S}}\rangle(t)$ close to unity, while pump-off emission separates the coherent dark flash from monotonic bright and full-Hilbert melted ($U=1.4\,t_0$) decay and $C_{\mathrm{ch}}(\omega)$ stays over an order of magnitude below $\rho_{\mathrm{th}}$. Doublon-truncation checks on $N=8$ [Fig.~\ref{fig:sm_driven_1d}(c)] confirm close agreement among $N_D\le 1$, $N_D\le 2$, and full $N_D\le 4$ ($\langle P_{\mathcal{S}}\rangle\approx 0.99$ dark, $0.92$ bright). Across $N=6$--$12$ [Fig.~\ref{fig:sm_driven_1d}(d)], the pre-switch-off baseline drops monotonically ($0.118\to 0.048$) toward the $N=32$ ideal limit, raising flash contrast from $1.5\times$ to $3.1\times$ while intensive diagnostics remain stable ($\langle D\rangle_{\mathrm{ss}}\sim 1.3\text{--}2.1\times 10^{-3}$, $C_{\mathrm{dk}}/C_{\mathrm{th}}\le 10^{-2}$, $\langle P_{\mathcal{S}}\rangle>0.97$).

\section{Beyond the Rotating-Wave Approximation}
\label{sm:crt}

To test the validity of the rotating-wave approximation (RWA) in the closed system, we restore both the counter-rotating terms (CRT) and the gauge-invariant dipole self-energy (DSE):
\begin{equation}
\begin{aligned}
    H_{\mathrm{full}} &= H_{f} + \omega_c a^\dagger a + \frac{g}{\sqrt{N}}(a + a^\dagger)(\eta^+ + \eta^-) \\
    &\quad + \frac{g^2}{N\omega_c}(\eta^+ + \eta^-)^2,
\end{aligned}
\label{eq:sm_H_crt}
\end{equation}
at resonance $\omega_c=E_g$. Because $a+a^\dagger$ acts solely on $\mathcal{S}_{\mathrm{ph}}$ and $\eta^\pm$ preserve $\mathcal{S}_0$, the zero-doublon subspace $\mathcal{S}=\mathcal{S}_0\otimes\mathcal{S}_{\mathrm{ph}}$ remains strictly decoupled at exact band matching ($\delta t=0$) for any coupling ratio $g/\omega_c$. What changes beyond the RWA is the dynamics \emph{within} $\mathcal{S}$, since CRT breaks total excitation conservation $M=n_e+n_p$ down to parity $\Pi=(-1)^{n_e+n_p}$.

\begin{figure*}[t]
    \centering
    \includegraphics[width=0.98\textwidth]{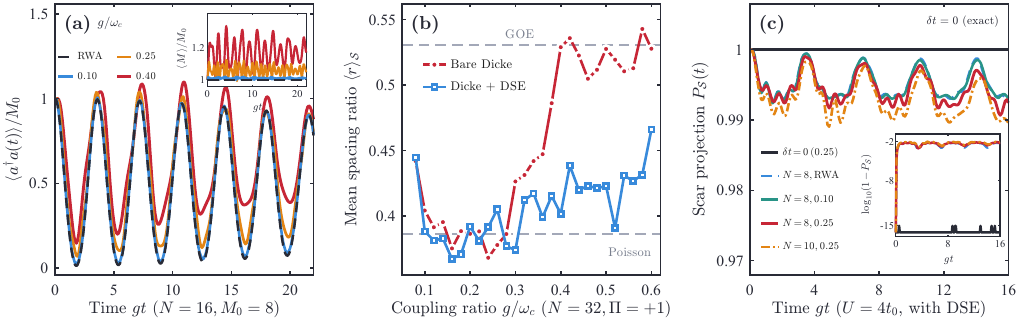}
    \caption{Closed-system verification beyond the rotating-wave approximation (CRT + DSE). (a) Exact inside-$\mathcal{S}$ revivals $\langle a^\dagger a(t)\rangle/M_0$ ($N=16, M_0=8$, with DSE) for $g/\omega_c=0$ (RWA) to $0.40$; inset tracks $\langle M(t)\rangle/M_0$. (b) Intra-scar mean level-spacing ratio $\langle r\rangle_{\mathcal{S}}$ ($N=32, \Pi=+1$) comparing the bare Dicke model against Dicke + DSE, with GOE ($0.5307$) and Poisson ($0.3863$) lines. (c) Interacting 1D chain projection $P_{\mathcal{S}}(t)$ at $U=4\,t_0$ ($N=8$ full space, $N=10$ with $N_D\le 2$); inset shows $\log_{10}(1-P_{\mathcal{S}})$, confirming machine-precision decoupling at $\delta t=0, g/\omega_c=0.25$ and robust Mott protection at $\delta t=0.16\,t_0$.}
    \label{fig:sm_crt}
\end{figure*}

Figure~\ref{fig:sm_crt} verifies three closed-system regimes numerically. First, exact diagonalization inside $\mathcal{S}$ ($N=16, M_0=8, N_{\mathrm{ph}}=64$, photon cutoff tail $<10^{-25}$) shows that RWA revivals remain quantitatively accurate up to $g/\omega_c\lesssim 0.10$, whereas ultrastrong coupling ($g/\omega_c=0.25, 0.40$) generates $M$-nonconserving oscillations and gradual intra-scar dephasing [Fig.~\ref{fig:sm_crt}(a)]. Second, evaluating the intra-scar level-spacing ratio $\langle r\rangle_{\mathcal{S}}$ in the even-parity sector $\Pi=+1$ ($N=32, N_{\mathrm{ph}}=130$, $E/\omega_c\in[10,55]$) demonstrates that while the bare Dicke model transitions toward GOE chaos ($\langle r\rangle_{\mathcal{S}}\approx 0.528$ at $g/\omega_c\ge 0.50$), the gauge-invariant DSE term strongly suppresses intra-scar chaos ($\langle r\rangle_{\mathcal{S}}=0.423$ at $g/\omega_c=0.50$) [Fig.~\ref{fig:sm_crt}(b)]. Third, interaction-picture RK4 simulations of interacting 1D chains in the $(K=0, R=+1)$ sector ($U=4\,t_0$, $N=8$ full space $N_D\le 4$ and $N=10$ with $N_D\le 2$, cutoff tail $<10^{-10}$) confirm exact decoupling to machine precision at $\delta t=0$ ($\max_t[1-P_{\mathcal{S}}(t)]\le 1.2\times 10^{-15}$ at $g/\omega_c=0.25$) and robust Mott prethermalization at $\delta t=0.16\,t_0$ ($P_{\mathcal{S}}(t)\ge 0.989$ across $gt\in[0,16]$ up to $g/\omega_c=0.25$) [Fig.~\ref{fig:sm_crt}(c)]. In the open-system simulations, we restrict attention to the strong-coupling RWA regime ($g/\omega_c\lesssim 0.1$), where standard bare-mode Lindblad jump operators $\mathcal{D}[a]$ apply; extending driven-dissipative dynamics into ultrastrong coupling ($g/\omega_c\gtrsim 0.2$) would require a dressed-state master equation.

\section{Numerical Methods}
\label{sm:methods}

All numerical simulations employ four standard many-body algorithms selected according to system dimensionality and whether cavity dissipation is present, summarized together with their exact figure usage in Table~\ref{tab:methods_map}.

\begin{table*}[tbp]
    \centering
    \caption{Summary of the four core numerical methods and where each is used across the Main Text and Supplemental Material.}
    \label{tab:methods_map}
    \footnotesize
    \renewcommand{\arraystretch}{1.15}
    \setlength{\tabcolsep}{5pt}
    \begin{tabular}{l p{5.9cm} l l}
        \toprule
        \textbf{Method} & \textbf{Scope} & \textbf{Main Text} & \textbf{SM} \\
        \midrule
        Exact diagonalization \& Krylov & Sector/$\mathcal{S}$ ED ($N\le 1024$), Krylov/RK4 evolution, and spectral filtering ($\mathcal{D}\le 3.8\times 10^8$) & Figs.~\ref{fig:eth_spectrum}, \ref{fig:nonlinear_dynamics} & Figs.~\ref{fig:sm_spec_qfi}--\ref{fig:sm_param}, \ref{fig:sm_crt}, \ref{fig:sm_cm_probes} \\
        Kernel polynomial method (KPM) & Jackson-damped Chebyshev spectra; typicality for $\rho_{\mathrm{th}}$ & Figs.~\ref{fig:nonlinear_dynamics}(d), \ref{fig:open_system}(c) insets & Figs.~\ref{fig:sm_mott_fgr}(a)--(b), \ref{fig:sm_driven}--\ref{fig:sm_driven_1d} \\
        2D tensor networks (GSE-TDVP) & Conserving MPS dynamics on $2\times 4$--$6\times 6$ lattices ($N\le 36$) & Fig.~\ref{fig:nonlinear_dynamics}(a)--(b) & Fig.~\ref{fig:sm_2d_scaling}(b)--(c) \\
        Quantum trajectories (RK4-MCWF) & Lindblad unraveling in $\mathcal{S}$ ($N\le 64$) and 1D/2D interacting sectors ($N\le 12$) & Fig.~\ref{fig:open_system}(a)--(c) & Figs.~\ref{fig:sm_driven}--\ref{fig:sm_driven_1d} \\
        \bottomrule
    \end{tabular}
\end{table*}

\textit{Exact diagonalization, Krylov evolution, and Chebyshev filtering.---}Full and momentum-sector exact diagonalization (ED) are used for spectral entanglement and detuning sweeps in Fig.~\ref{fig:eth_spectrum} and Fig.~\ref{fig:sm_spec_qfi}, while strictly inside-scar diagnostics exploit the $(d_M)$-dimensional tridiagonal matrix $H_{\mathcal{S}}^{(M)}$ up to $N=1024$. Unitary real-time dynamics of large interacting closed systems---including 1D $N=12,14$ ($M=6,7$, up to $\mathcal{D}=2.59\times 10^7, \dim_{K=0}=1.85\times 10^6$) and 2D $3\times 4$ ($M=6$, $\mathcal{D}=1.78\times 10^6$) as well as full-$D_4$ symmetry-reduced 2D periodic tori up to $7\times 7$ ($M=3$, $\mathcal{D}=3.41\times 10^8\to 8.71\times 10^5$) in Fig.~\ref{fig:sm_2d_scaling}(a),(c)---are integrated with sparse Lanczos--Krylov time stepping. To extend the mid-spectrum bulk entanglement scaling in Fig.~\ref{fig:eth_spectrum}(a) inset beyond full ED ($N\le 10$) to $N=12,14,16$ ($\mathcal{D}=1.78\times 10^6, 2.59\times 10^7, 3.83\times 10^8$), we apply a matrix-free Chebyshev Gaussian spectral filter $e^{-(H-\bar{E})^2/(2\sigma^2)}\ket{r}$ to Haar-random states $\ket{r}$ centered at $\bar{E}=\Tr(H)/\mathcal{D}$, followed by block-diagonal SVD; this reproduces full ED within $0.50\%$ at $N=10$ ($\bar{S}_B=6.459$ versus $6.427$) and yields $\bar{S}_B=7.854, 9.251, 10.658$ at $N=12,14,16$.

\textit{Kernel polynomial method (KPM) and dynamical quantum typicality.---}To evaluate spectral densities of the form $S_\phi(E)=\bra{\phi}\delta(E-H)\ket{\phi}$---specifically $A_{\mathcal{S}}(E)=\sum_{n=0}^M\bra{\Phi_n^{(M)}}\delta(E-H)\ket{\Phi_n^{(M)}}$ in Fig.~\ref{fig:nonlinear_dynamics}(d) inset, the FGR density of states $\bar{\rho}_{\mathrm{FGR}}(E)$ in Fig.~\ref{fig:sm_mott_fgr}(a)--(b), and the charge current spectral function $C_{\mathrm{ch}}(\omega)$ in Fig.~\ref{fig:open_system}(c) inset and Fig.~\ref{fig:sm_driven}(b),(d)---without full diagonalization or Lanczos discretization ripples, we use the Chebyshev kernel polynomial method~\cite{Weisse2006RMP}. After estimating the extremal eigenvalues $b\pm a$ via Lanczos and rescaling $\tilde{H}=(H-b)/a$ into $[-1,1]$, we expand
\begin{equation}
    S_\phi(E) = \frac{1}{\pi a\sqrt{1-\tilde{E}^2}}\!\left[g_0\mu_0 + 2\sum_{n=1}^{N_{\mathrm{ch}}-1} g_n \mu_n T_n(\tilde{E})\right],
    \label{eq:sm_kpm}
\end{equation}
where $\tilde{E}=(E-b)/a$ and the Chebyshev moments $\mu_n=\bra{\phi}T_n(\tilde{H})\ket{\phi}$ are generated matrix-free through the three-term recurrence $\ket{\phi_{n+1}}=2\tilde{H}\ket{\phi_n}-\ket{\phi_{n-1}}$. Multiplying by the Jackson damping kernel $g_n=[(N_{\mathrm{ch}}-n+1)\cos\frac{\pi n}{N_{\mathrm{ch}}+1}+\sin\frac{\pi n}{N_{\mathrm{ch}}+1}\cot\frac{\pi}{N_{\mathrm{ch}}+1}]/(N_{\mathrm{ch}}+1)$ suppresses Gibbs ringing, guarantees strict positivity $S_\phi(E)\ge 0$, and imposes a uniform near-Gaussian resolution $\sigma\simeq\pi a/N_{\mathrm{ch}}$ (evaluated at Gaussian resolution $\sigma=0.50\,t_0$ for all conductivity plots in Fig.~\ref{fig:open_system}(c) and Fig.~\ref{fig:sm_driven}(b)). For the thermal bulk reference $\rho_{\mathrm{th}}$ in Fig.~\ref{fig:open_system}(c) and Fig.~\ref{fig:sm_driven}(b),(d), we employ dynamical quantum typicality~\cite{Jin2021JPSJ}, cooling $12$--$40$ Haar-random states in the complete untruncated Hilbert space via imaginary-time Lanczos $e^{-\beta H_f/2}\ket{r}$ with $\beta$ tuned to match the steady-state fermionic energy $\langle H_f\rangle$.

\textit{2D tensor-network evolution (GSE-TDVP).---}Full-Hamiltonian 2D square-lattice evolutions are performed using particle-number- and excitation-conserving snake-MPS time-dependent variational principle evolution with global subspace expansion (\texttt{ITensorMPS.jl}~\cite{Haegeman2016,Yang2020,Fishman2022}), covering unperturbed dynamics up to $4\times 6$ ($N=24$) in Figs.~\ref{fig:nonlinear_dynamics}(a)--(b) and perturbed finite-density dynamics ($m\approx 1/2$) up to $6\times 6$ ($N=36, M=18$) initialized with exact iterative Dicke-ladder seeding in Fig.~\ref{fig:sm_2d_scaling}(b)--(c).

\begin{figure*}[t]
    \centering
    \includegraphics[width=0.98\textwidth]{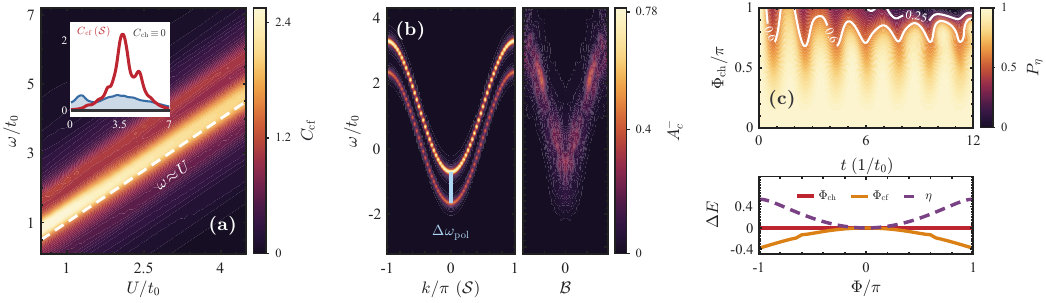}
    \caption{Solid-state electronic signatures of exact ($\delta t=0$) polaritonic scars ($N=8, M=4$). (a) Counterflow current-current spectrum $C_{\mathrm{cf}}(\omega/t_0, U/t_0)$ showing a sharp peak along $\omega\approx U$; inset ($U=3.5\,t_0$) contrasts $C_{\mathrm{cf}}(\mathcal{S})$ (red) and identically vanishing charge response $C_{\mathrm{ch}}\equiv 0$ (black) against the metallic bulk $\mathcal{B}$ (blue). (b) Momentum-resolved photoemission spectrum $A_c^-(k,\omega)$ contrasting coherent polariton-split branches in $\mathcal{S}$ ($\Delta\omega_{\mathrm{pol}}$) with the incoherent bulk continuum $\mathcal{B}$. (c) Peierls-flux response: upper panel shows rapid decay of Yang $\eta$-pairing fidelity $P_\eta(t)$ under charge flux $\Phi_{\mathrm{ch}}$, while lower panel contrasts exact charge-flux flatness ($\Phi_{\mathrm{ch}}$, red) of polaritonic scars with finite counterflow-flux curvature ($\Phi_{\mathrm{cf}}$, amber) and $\eta$-pairing stiffness ($\eta$, purple).}
    \label{fig:sm_cm_probes}
\end{figure*}

\textit{Driven-dissipative quantum trajectories (RK4-MCWF).---}Open-system Lindblad dynamics Eq.~\eqref{eq:lindblad} are simulated with the Monte Carlo wave-function (MCWF) quantum-trajectory method~\cite{Dalibard1992PRL,Daley2014AdvPhys}, alternating fourth-order Runge--Kutta evolution under $H_{\mathrm{eff}}=H-\omega_d\Lambda+H_d-i\frac{\kappa}{2}a^\dagger a$ with stochastic photon-loss jumps $\ket{\psi}\mapsto a\ket{\psi}/\|a\ket{\psi}\|$. For the ideal $\delta t=0$ map and resonant inset in Fig.~\ref{fig:open_system}(a) ($N=8$--$64, \kappa=0.35g$), Liouvillian invariance restricts trajectories to the $(N+1)\times(N_{\mathrm{ph}}+1)$ subspace with photon cutoff $N_{\mathrm{ph}}$ guided by Eq.~\eqref{eq:sm_detuned_contour}. For finite-$\delta t$ interacting 2D lattices in Fig.~\ref{fig:open_system}(b)--(c) ($3\times 4, N=12$) and Fig.~\ref{fig:sm_driven} ($2\times 3$--$3\times 4$, $N=6$--$12$), we propagate sparse \texttt{ComplexF32} trajectories in the 2D translation- and reflection-symmetric $(\mathbf{K}=(0,0), R_x=+1, R_y=+1)$ sector (using bond-symmetric $W_1=W_1'=(1.1-0.45)/2=0.325\,t_0$, which preserves $R_{x,y}$ while breaking $\mathrm{SU}(2)$ and particle--hole symmetry), relaxing up to $gt_{\mathrm{off}}=42$ (dark $0.36g$), $gt_{\mathrm{off}}=46$ (melted $U=2\,t_0$), and $gt_{\mathrm{off}}=58$ (bright $0.54g$) with a second-order midpoint Poisson jump probability $1-\exp[-\frac{\kappa}{2}(\langle a^\dagger a\rangle_t+\langle a^\dagger a\rangle_{t+dt})dt]$. In the 2D large-$U$ prethermal regime ($U=6\,t_0, \delta t=0.12\,t_0$), small doublon occupancy allows single-doublon evolution ($N_D\le 1, \dim_+=3{,}190$ on $3\times 4$), whereas the melted bulk ($U=2\,t_0$) keeps the full sector ($N_D\le 6, \dim_+=57{,}010$). To compute $C_{\mathrm{ch}}(\omega)$, steady-state trajectory snapshots at $g(t-t_{\mathrm{off}})\in\{-1,0\}$ are acted upon by the $R_x$-odd charge current $J_{\mathrm{ch}}:(R_x=+1)\to(R_x=-1)$ (mapping $N_D\le 1$ without truncation into $N_D\le 2, \dim_-=18{,}542$ on $3\times 4$) and evaluated with \texttt{ComplexF64} Jackson-KPM.

\section{Solid-State Probes and Experimental Platforms}
\label{sm:platforms}

\subsection{Photoemission and Flux Signatures}

In addition to cavity emission, the exact band-matching condition Eq.~\eqref{eq:matching} produces distinct electronic signatures at $\delta t=0$ that separate polaritonic scars from both chaotic bulk states and standard superconducting $\eta$-pairing towers [Fig.~\ref{fig:sm_cm_probes}]. Because $J_{\mathrm{ch}} P_{\mathcal{S}}=0$ while the counterflow (exciton) current $J_{\mathrm{cf}}=it_0\sum_{\mathbf{r}}(c_{\mathbf{r}+\hat{\mathbf{x}}}^\dagger c_{\mathbf{r}}-v_{\mathbf{r}+\hat{\mathbf{x}}}^\dagger v_{\mathbf{r}}-\mathrm{H.c.})$ creates virtual single-doublon pairs near energy $U$, every scar eigenstate exhibits identically vanishing charge response ($C_{\mathrm{ch}}(\omega)\equiv 0$) alongside a sharp counterflow resonance tracking $\omega\approx U$, in contrast to the broadband metallic conductivity of the bulk $\mathcal{B}$ [Fig.~\ref{fig:sm_cm_probes}(a)]. In single-particle photoemission $A_c^-(k,\omega)=\sum_\nu|\bra{\nu}c_k\ket{\psi}|^2\delta(\omega+E_\nu-E_\psi)$, a scar state displays two coherent polariton-split quasiparticle branches separated by $\Delta\omega_{\mathrm{pol}}$, whereas an energy-matched bulk state yields an incoherent continuum [Fig.~\ref{fig:sm_cm_probes}(b)]. Finally, threading a charge Peierls flux $\Phi_{\mathrm{ch}}$ (assigning identical phases $e^{i\Phi_{\mathrm{ch}}/N}$ to both $c$ and $v$ hoppings) leaves Eq.~\eqref{eq:matching} intact so scar energies remain completely flat ($\Delta E=0$), whereas a counterflow flux $\Phi_{\mathrm{cf}}$ (opposite phases $e^{\pm i\Phi_{\mathrm{cf}}/N}$) induces finite curvature and Yang's $\eta$-pairing states undergo rapid decoherence under $\Phi_{\mathrm{ch}}$ ($P_\eta$ drops steeply) [Fig.~\ref{fig:sm_cm_probes}(c)]~\cite{Scalapino1993PRB}.

\subsection{Experimental Platforms and Parameter Estimates}

Table~\ref{tab:solidstate_app} lists representative parameter ranges for two solid-state candidates for Eq.~\eqref{eq:matching}. In the uniform branch ($\mathbf{Q}=0, t_c=+t_v$), twisted $\mathrm{WSe}_2/\mathrm{WSe}_2$ moir\'e homobilayers ($\theta\approx 3.5^\circ$--$5^\circ$) in planar THz split-ring or photonic-crystal microcavities have layer-exchange symmetry favoring equal-sign hoppings $t_c\approx +t_v$. Dual-gate screening and twist angle tune $U/t_0\approx 3$--$20$ into the 2D large-$U$ prethermal regime, while $\lambda_c\gg a_M$ avoids diffraction limits~\cite{Wu2018PRL,Regan2020Nature,Tang2020Nature,Ma2021Nat,Schlawin2022}. In the staggered branch ($\mathbf{Q}=\boldsymbol{\pi}, t_c=-t_v$), displacement-field-gapped bilayer graphene ($m_e\approx m_h\implies t_c\approx -t_v$) with a square electrostatic superlattice ($a_{\mathrm{SL}}\approx 50$--$80\;\mathrm{nm}$, $U/t_0\approx 2$--$10$) inside an isotopically enriched hBN hyperbolic-phonon-polariton nanocavity satisfies $\lambda_{\mathrm{pol}}=2a_{\mathrm{SL}}$~\cite{Dai2014Science,Forsythe2018NatNano,BarconsRuiz2022NatMat}. The loss rate $\kappa=0.35g$ used in Fig.~\ref{fig:open_system} lies within demonstrated quality factors of both planar THz microcavities and hBN nanocavities ($\kappa/g\sim 0.1$--$0.5$).

Full-Hilbert open-cavity Lindblad tests ($N=4, M\le 2$) combining simultaneous hopping mismatch ($\delta t=0.10\,t_0$), differential disorder ($\delta\mu=0.05\,t_0$), cavity phase jitter ($\delta\phi=0.08\;\mathrm{rad}$), and cavity loss ($\kappa=0.08g$) maintain a large-$U$ survival of $\bar{P}_{\mathcal{S}}=0.982$. Including local exciton dephasing and non-radiative recombination ($\gamma_\phi=\gamma_{\mathrm{nr}}=\gamma$) shows that local matter decoherence is the main solid-state bottleneck~\cite{Ma2025PRL}, requiring $\gamma/g\lesssim 0.02$ to retain $>3\times$ revival contrast.

\begin{table}[tbp]
    \centering
    \caption{Representative solid-state parameter ranges for uniform ($t_c=+t_v$) and staggered ($t_c=-t_v$) realizations of Eq.~\eqref{eq:matching}.}
    \label{tab:solidstate_app}
    \scriptsize
    \renewcommand{\arraystretch}{1.15}
    \setlength{\tabcolsep}{2.2pt}
    \begin{tabular}{lcc}
        \toprule
        Parameter & \textbf{TMD Moir\'e} ($+t_v$) & \textbf{Gapped BLG} ($-t_v$) \\
        \midrule
        Lattice / $a$ & 2D triang., $4$--$5\;\mathrm{nm}$ & 2D square, $50$--$80\;\mathrm{nm}$ \\
        Cavity / $\mathbf{Q}$ & THz cavity ($\mathbf{Q}=0$) & hBN HPhP ($\lambda_{\mathrm{pol}}=2a_{\mathrm{SL}}$) \\
        $t_0,\; U/t_0$ & $2$--$6\;\mathrm{meV},\; 3$--$20$ & $1$--$4\;\mathrm{meV},\; 2$--$10$ \\
        $E_g=\hbar\omega_c$ & $10$--$35\;\mathrm{meV}$ & $100$--$190\;\mathrm{meV}$ \\
        $g,\; \kappa/g$ & $1$--$5\;\mathrm{meV},\; 0.1$--$0.5$ & $2$--$8\;\mathrm{meV},\; 0.1$--$0.5$ \\
        Tolerances & $\delta t/t_0\!\lesssim\!0.16,\;\delta\mu/t_0\!\lesssim\!0.05$ & $\delta t/t_0\!\lesssim\!0.12,\;\delta\phi\!\lesssim\!0.1$ \\
        $T_{\mathrm{rev}}\;\mathrm{vs.}\;\tau_\kappa$ & $0.4$--$2\;\mathrm{ps}\lesssim 1$--$8\;\mathrm{ps}$ & $0.2$--$1\;\mathrm{ps}\lesssim 0.8$--$6\;\mathrm{ps}$ \\
        \bottomrule
    \end{tabular}
\end{table}

Programmable synthetic quantum platforms provide clean near-term testbeds with minimal local decoherence. Spin-polarized ultracold $^{40}\mathrm{K}$ or $^{6}\mathrm{Li}$ fermions loaded into $s$/$p$-band optical lattices inside high-finesse optical cavities ($\lambda_c=2a_{\mathrm{lat}}$, $|t_p+t_s|/t_0\lesssim 0.05$, $\kappa/g\sim 0.03$--$0.5$)~\cite{Roux2020,Mivehvar2021} and dual-rail superconducting circuit quantum electrodynamics transmon or fluxonium arrays coupled to a shared microwave bus ($\delta t/t_0\lesssim 0.03$, $\kappa/g\sim 0.03$--$0.5$)~\cite{Blais2021,Zhang2023NatPhys} allow direct tomography of the scar triangle, nonlinear revivals, Mott-gapped spectral resurrection, and the pump-off superradiant flash.

\end{document}